\documentclass[twocolumn]{aastex7}
\usepackage{graphicx} 
\usepackage[table,dvipsnames]{xcolor} 
\usepackage{float}
\usepackage{soul} 
\usepackage{natbib}
\usepackage{amsmath}	
\usepackage{svg}
\usepackage{xspace}
\usepackage{hyperref} 

\graphicspath{{./figures/}}
\usepackage{pgfplotstable}

\providecommand{\mj}{\ensuremath{\rm \,M_{\rm J}}}
\providecommand{\msun}{\ensuremath{\,M_\Sun}}
\providecommand{\rsun}{\ensuremath{\,R_\Sun}}

\providecommand{\rj}{\ensuremath{\rm \,R_{\rm J}}}

\begin{document}

\title{Host Star Metallicity is a Faulty Predictor for Transiting Brown Dwarf Radius Evolution}

\author[sname=Hewitt, gname=Makaena]{Makaena Hewitt}
\affiliation{Department of Physics, American University, 4400 Massachusetts Ave NW, Washington, DC, 20016, USA}
\affiliation{Institute for Astronomy, University of Hawai‘i, 2680 Woodlawn Drive, Honolulu, HI 96822, USA}
\email{mh3250a@american.edu}
\author[sname=Carmichael, gname=Theron]{Theron W. Carmichael}
\affiliation{Institute for Astronomy, University of Hawai‘i, 2680 Woodlawn Drive, Honolulu, HI 96822, USA}
\email{tcarmich@hawaii.edu}

\begin{abstract} 
   We investigate the discrepancy between observed and predicted radii of transiting brown dwarfs with a focus on the role of metallicity of both the host star and companion brown dwarf. Through the lens of brown dwarf radius evolution, we investigate what, if any, correlation there is between the metallicity of the host star to that of the brown dwarf.  Using a population of 57 transiting brown dwarfs hosted by AFGK stars, and with measured orbital, stellar, and substellar parameters from the known literature, we compare observed radii to predictions from substellar evolutionary models which account for strongly and weakly irradiated atmospheres. We also consider the effects of tidal heating and the secondary effects that metallicity has on the brown dwarf atmosphere. Our results imply that the metallicities of the host star and its companion brown dwarf do not clearly correlate as a means to qualitatively predict the radius, and that the resulting dispersion in brown dwarf radii as a consequence of metallicity is consistent with model predictions. This study also compiles parameters from the published literature for 72 transiting brown dwarfs in an effort to provide the community with an up-to-date catalog.

\end{abstract}


\section{Introduction}\label{sec:intro}
    Although brown dwarfs are thought of as failed stars because they lack the mass required to sustain hydrogen fusion, they still undergo nuclear fusion, primarily burning deuterium typically for only a few hundred million years, a small fraction of their total life span \citep{thetheoryburrows}. This ability to generate energy through nuclear processes distinguishes them from giant planets and defines their physical and evolutionary behavior. Despite their early life similarities with stars, brown dwarfs do not stabilize through sustained hydrogen fusion and the resulting energy, and therefore exist as an intriguing intermediate category between planets and stars. The upper and lower mass boundaries of brown dwarfs are contested, as the minimum mass required to sustain nuclear fusion depends on the type of fusion and the object's composition. For example, deuterium burning may occur in massive planetary objects at a mass as low as 10-11$\mj$ \citep{Spiegel, irradiationmodels}, while hydrogen burning may be possible in brown dwarfs with masses as low as 60$\mj$, depending on their metallicity and helium abundance \citep{Diamondback}. Brown dwarfs closer to the lower mass limit are believed to form like giant planets through core accretion, whereas brown dwarfs closer to the upper mass limit form more similarly to stars through gravitational instability in molecular clouds \citep{KratterLodato2016, JoseCaballero}. Though the traditional limits of 13 and 80$\mj$ are broadly accurate, they do not provide much insight into which of these two formation mechanisms apply to any given brown dwarf (henceforth ``BD''). 
    
    A key characteristic of BD evolution can be traced by the radius. Initially, the radius is supported by deuterium fusion in the very early stages of the brown dwarf's life. When the deuterium fuel is exhausted, brown dwarfs undergo gravitational contraction, and an outward balancing force arises in the form of electron degeneracy pressure, halting gravitational collapse and stabilizing the brown dwarf's radius after it burns through its deuterium supply. As a result, their radii are expected to evolve monotonically, continuously contracting as they cool over time and eventually approach a minimum radius dictated by this degeneracy pressure \citep{Burrows2011, Chabrier2023, Phillips2020}. Because free floating brown dwarfs undergo this monotonic evolution, they can be seen as time capsules in space, as they may retain clues about distinct formation and accretion histories and offer insight into the environments and processes that shaped their formation.  
    However, transiting brown dwarfs do not evolve as straightforwardly as their free floating counterparts due to their proximity and relationship with their host star. This is evident as a large fraction of transiting brown dwarfs show evidence of radius inflation, meaning that their radii are underpredicted by substellar evolutionary models and generally do not agree with the above monotonic theory of evolution to within 10-15\% \citep{Mehrotra2026, Beatty2026}.

    This discrepancy in observed radii versus predicted radii has many confounding factors. The best understood factor that astronomers believe has led to this discrepancy is the incident flux or irradiation from a host star \citep[e.g.][]{DemorySeager2011, irradiationmodels}. Even when accounting for this \citep[e.g.][]{irradiationmodels}, up to 15\% of transiting brown dwarfs have radii underpredicted by models. Another factor in BD radius evolution is tidal heating from the proximity to the host star, and while this is less understood, it has been found by works like \cite{Ferreira2026} that generally, the radius evolution of brown dwarfs is minimally influenced by tidal heating, even for BDs on very close-in orbits. Other factors like initial core mass or the ``anomalous heating efficiency'' are thought to contribute to larger BD radii but not to the degree of the discrepancy seen by some of the latest substellar evolution models \citep[e.g.][]{Bobcat, Diamondback, irradiationmodels}.
    
    Arguably the least explored factor influencing the radius evolution of transiting brown dwarfs is metallicity. Specifically the metallicity of the brown dwarf and its relation to that of the host star. All modern theoretical frameworks for BD evolution that modulate metallicity, [M/H], \citep[e.g.][]{Phillips2020,Bobcat, Chabrier2023, Diamondback, RedDiamondback} show that a spread from low to high [M/H] in BDs correlates to a smaller to larger radius, respectively. Given the difficulty in directly measuring [M/H] of a transiting BD, we are left with few tools to precisely test this theory. From this, the idea that a clear correlation exists between stellar host iron abundance ([Fe/H]) and substellar companion bulk metallicity as a predictor of radius has steadily gained traction in recent literature \citep[e.g.][]{Carmichael2020, Larsen2025, Barkaoui2025, Mireles2026, Adams2026} to explain radius discrepancies between models and data based on otherwise well-established theory on the radius--metallicity relation for all brown dwarfs.
    
    To better understand this subtle, yet widely invoked claim, first consider the conventional wisdom we assume in that substellar companions above a certain mass \citep[e.g. $>4\mj$ from][]{KratterLodato2016} plausibly form from the same material as and via a similar mechanism to their host star and thus would have similar bulk compositions, thus indirectly validating the claim of shared host--companion metallicity. While this may be true in isolation and at the time of formation, when more comprehensively considering the history of the companion brown dwarf, namely the migration history and divergent evolution mechanisms between star and BD (e.g. hydrogen vs. deuterium fusion), we might then confront the idea that the brown dwarf's composition changes meangingfully from the host star's over time. 
    
    In addition, given that all conventional theories assume a spread in BD radius at a given mass and age over a range of metallicity, this means we expect a natural scatter in BD radius solely as a result of the variance in their metallicity distribution. If one could accurately account for all other factors impacting the radii of transiting BDs, then the magnitude in radius scatter for BDs ought to be proportionate to the scatter in metallicity. Should this apparent dispersion in BD radius in the observed population reveal itself, then we may at least claim validity from this aspect of BD evolutionary frameworks.
    
    This study aims to explore the ways in which brown dwarf radius measurements deviate from model predictions through the lens of the unknown metallicity of the brown dwarf and the known metallicity of its host star. We aim to demonstrate whether or not host and companion metallicity clearly correlate and whether or not the dispersion in BD radius values is comparable to that claimed in substellar evolutionary theory. 

    Section \ref{sec:data} reviews the provenance of the sample we compile for this study. Section \ref{sec:analysis} discusses the substellar evolutionary models employed here, possible causes of radius inflation, and our findings on the connection between host and companion metallicity. Section \ref{sec:discuss} discusses possible explanations for the discrepancy between host star and companion brown dwarf metallicity as factors in the transiting brown dwarf radius anomaly.
 
\section{Brown Dwarf Parameters from Literature}\label{sec:data}
    This study uses results from the literature of transiting brown dwarfs \citep[][and references therein]{Carmichael2021, Henderson2024a, Larsen2025, Vowell2025, Beatty2026} to build a sample of transiting BD parameters (72 total shown in Table \ref{tab:parameters}). We also note which systems derive host star properties from the MESA Isochrones \& Stellar Tracks \citep[MIST,][]{mist1,mist2,mist3} as these were the most widely used isochrones to derive stellar properties, enabling us to curate a sample of systems with approximately uniformly analyzed ages (the types of priors and control over other inputs are still different depending on the study). We also use the re-estimated radii from \cite{Beatty2026} for some of the BDs here while using the full jointly fit solutions from \cite{Carmichael2021} for others to incorporate Gaia DR3 parallax measurements. 

    Literature sources typically derive host star's spectral energy distribution (SED) from 2MASS \citep{2MASS}, WISE \citep{WISE}, and Gaia \citep{gaia}. The effective temperature of the host star, $T_{\rm eff}$, is constrained by the SED and spectroscopic measurements. The SED provides $T_{\rm eff}$ and parallax provides the distance of the observer to the star, which, where relevant, uses the corrected zero-point offset for Gaia DR3 \citep{Lindegren2018}. Between the results of \cite{Carmichael2021} and \cite{Beatty2026}, all BDs orbiting AFGK stars discovered prior to Gaia DR2 have had their radii updated to include this information from Gaia DR3. These altogether generally yield the best constraints on the host star mass, radius, age, and temperature, though the total sample of 72 systems is non-homogeneous in analysis tools.
    
    There are expected inherent systematic offsets between studies that use different analysis tools to determine the host star properties, especially for M-dwarf host stars \citep{Mann2019}. Past studies that comprehensively examined the transiting BD population include M-dwarf primary systems in their results \citep{irradiationmodels, Mehrotra2026, Beatty2026} and have total sample sizes ranging from 31-50 brown dwarfs. M-dwarf hosts make up roughly 25\% of known transiting BD systems, which implicitly means that about as many transiting BDs (assuming coevality) will have severely unreliable radius and age determinations given how notoriously difficult these parameters are to obtain for M-dwarf stars \citep{Jackson2018, Irwin2018, Curtis2019, Mann2019}. In the sample of 72 transiting BDs we compile here, the mean and median uncertainties on the ages for M-dwarf hosts is 2.9 Gyr and 3.1 Gyr, respectively, compared to 1.6 Gyr and 1.0 Gyr, respectively, for AFGK hosts. Given this, we exclude M-dwarf host systems from our analysis unless otherwise explicitly stated, changing our effective sample size to 57 brown dwarfs that transit AFGK stars. We have deliberately chosen not to include the dozen or so transiting BDs orbiting white dwarfs in an effort to avoid post-main sequence stellar evolutionary phenomena from skewing our interpretations on the BD radius and metallicity evolution. The M26 models work under particular assumptions of main sequence orbital migration and stellar evolution for the BD that may be significantly inaccurate once a star becomes a white dwarf. 

    \begin{figure}[!h]
        \centering
        \includegraphics[width=0.98\linewidth]{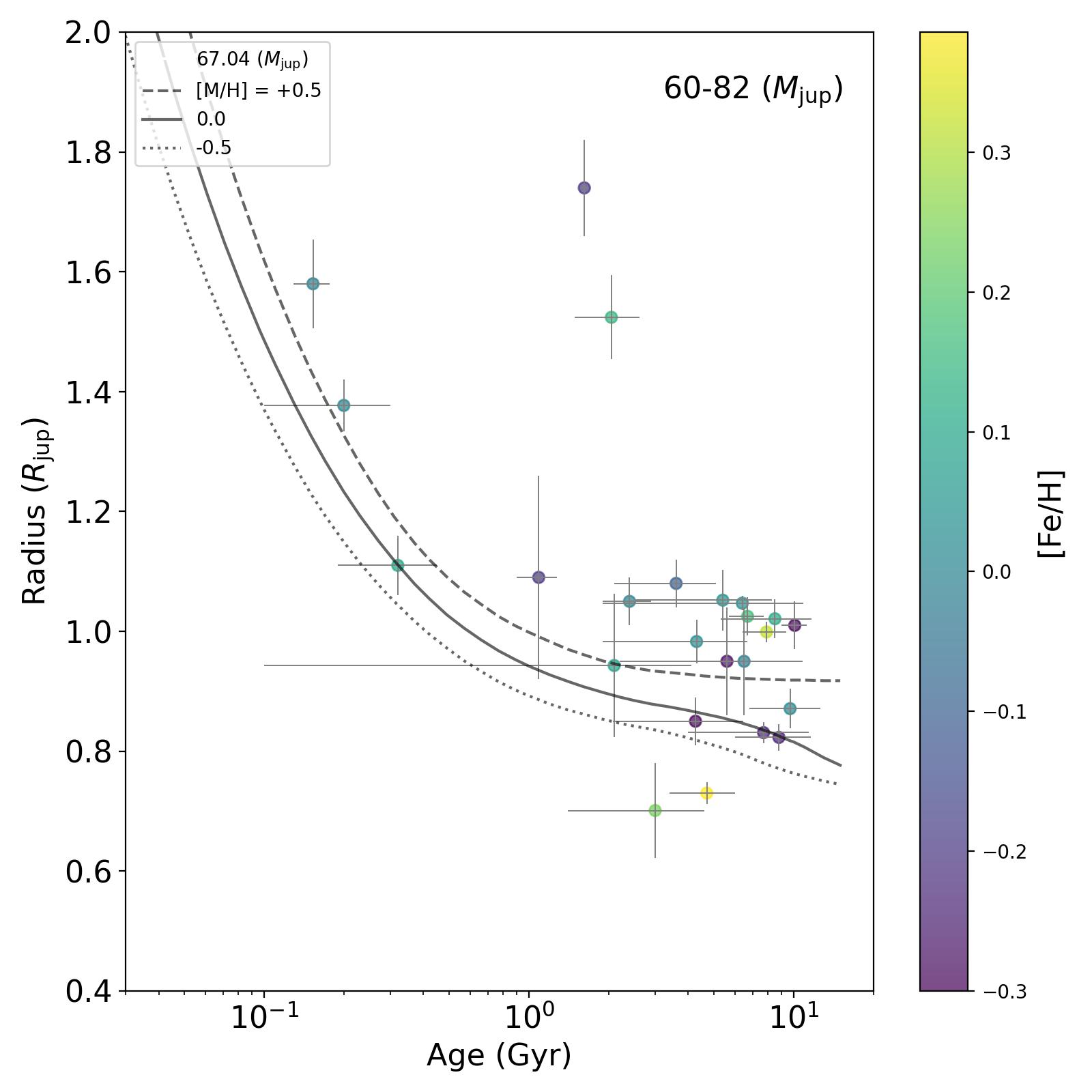}
        \caption{Age vs. radius of high-mass brown dwarfs ($>60\mj$) with the Sonora Red Diamondback \citep{RedDiamondback} models at different BD metallicities to demonstrate the expected effect of bulk composition on BD radii with age. We choose to show high-mass BDs as these are theorized to show the largest radius dispersion by substellar evolutionary models. The median age for the high-mass BD population is 4.5 Gyr and at this age, the Sonora Red Diamondback models predict about a 0.11 $\rj$ dispersion over $-0.5 < \rm [M/H] < +0.5$ similar to other model frameworks that modulate metallicity \citep[e.g.][]{Phillips2020, Bobcat}.}
        \label{fig:age_radius}
    \end{figure}
    
\section{Analysis}\label{sec:analysis}
    \subsection{Substellar models and expected radius dispersion}\label{subsec:models}
        Our analysis investigates the relationship between host star metallicity and the unknown metallicity of brown dwarf companions as a function of the brown dwarf's radius. Using measured parameters such as the orbital period and eccentricity of the brown dwarf, the host star’s temperature, radius, mass, metallicity and age, as well as the radius and mass of the brown dwarf, we compare the observed radii with their predicted radii from evolutionary models developed by \cite{irradiationmodels} (henceforth M26) and the Sonora Red Diamondback models \citep{RedDiamondback} (henceforth RDB). Utilizing these two sets of models while also accounting for plausible non-modeled factors contributing to radius inflation, we evaluate the limitations of the assumption of shared metallicity between the host star and its companion transiting brown dwarf.
        
        The Sonora Red Diamondback models are an extension of the Sonora Diamondback models \citep{Diamondback} and importantly, the RDB models expand the parameter space, namely in BD mass and age, eliminating the need for extrapolation. The RDB models comfortably accommodate the full range of observables from the transiting BD population (mass, radius, and age in particular) unlike the previous iteration which does not include parameter space for young ($<200$ Myr) BDs that were more massive than 30-40$\mj$.
        
        The M26 models from \cite{irradiationmodels} offer comparable full parameter space coverage with the additional inclusions of incident flux $\log_{10}{(F)}$, initial core mass fraction, and anomalous heating factor $\epsilon$. The M26 grids are coarser over core mass and $\epsilon$ and as M26 find, have much smaller effects on the radius evolution of irradiated BDs, so for the purposes of this work, we use the M26 grids with a core mass of $\rm 0\,M_\oplus$ and $\epsilon = 0\%$.
        
        Shown in Figure \ref{fig:age_radius}, the substellar evolutionary models aforementioned, and other past ones \citep{Burrows2011, Phillips2020, Chabrier2023} expect a metallicity-driven dispersion in BD radii of about 5-15\% depending on age and BD mass. This effect is amplified further with the presence of clouds in the atmosphere where, for example, two different BDs of equal metallicity but one cloud-free and one cloudy results in a similar dispersion in radius of 5-15\% depending on mass and age \citep[][]{Bobcat, Diamondback, RedDiamondback}.
    
        The M26 models also show a spread of 25\% in radius over the range of incident flux $6 < \log_{10}{(F)} < 10$ that they explore. The M26 models identify a critical flux of $\log_{10}{(F)} = 8$ (cgs units) above which a noticeable increase in radius inflation takes place. This radius spread decreases with mass for all BDs but only gets as small as 20\% for BDs older than roughly 100 Myr. \cite{Beatty2026} find a strong indication that there exists a roughly 10\% intrinsic radius dispersion from the underlying brown dwarf population from a thorough comparison of a suite of substellar evolutionary models, including RDB and M26. Lastly, we explicitly derive the present-day incident flux $\langle F_{\rm inc}\rangle = \sigma_{\rm B}T_{\rm eff}^4\left(\frac{R_\star}{a}(1-e^2/2)\right)^2$ for objects in our sample and note here that past (lesser) values of $\langle F_{\rm inc}\rangle$ are negligible on radius evolution for a range of slow, fast, and late migration pathways following from \cite{irradiationmodels}.

    \subsubsection{Considering Tidal Heating}\label{sec:tides}
\begin{figure}[!ht]
            \centering
             \includegraphics[width=0.98\linewidth, trim={0.0cm 0.0cm 1.0cm 1.0cm}]{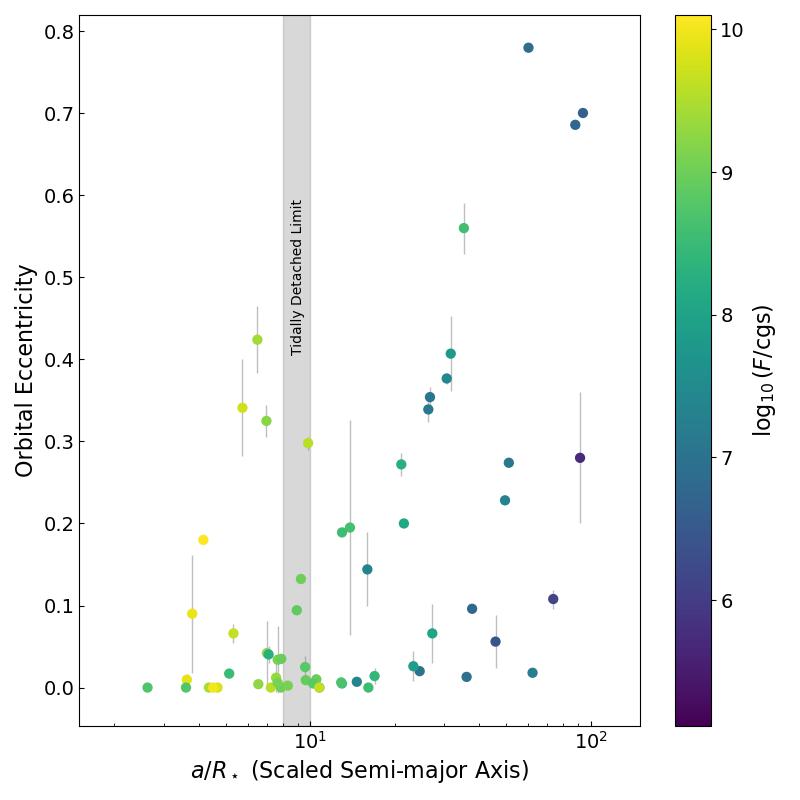}
            \caption {Eccentricity vs. scaled semi-major axis, colored by log incident flux, for transiting brown dwarfs, M-dwarf host star systems included. The gray line identifies the tidal detachment limit for gas giant planets identified in \cite{Rice2022}. Tidal heating is not likely a strong driver of radius inflation in this population.}
            \label{fig:tidaldetachment}
        \end{figure}

        In addition to inward migration, some brown dwarfs have eccentric orbits. As seen in Figure \ref{fig:tidaldetachment}, about 40\% of observed brown dwarfs have an orbital eccentricity greater than 0.1, making a significant portion of the brown dwarf population potentially susceptible to tidal heating. At periastron, brown dwarfs experience tidal heating, or the gravitational deformation of its shape as a result of the increased gravitational pull from its host star. This deformation is sometimes thought to be responsible for radius inflation, as it causes friction and internal heating within the brown dwarf \citep{OGTidalHeating2001, TidalHeating2, TidalHeating}. 

        However, eccentricity is not the only factor in determining the brown dwarf's susceptibility to tidal heating, as the distance between the host star and the companion matters as well. The scaled semi-major axis a/$R_{\star}$ determines if a companion, in this case brown dwarf, is tidally ``attached'' or ``detached''. If the companion is tidally detached \citep[e.g. an $a/R_\star \gtrsim 10$ from][]{Rice2022}, it will not experience the effects of tidal heating despite its eccentricity. Even for BDs that do experience tidal heating, the energy from this process dissipates and may result in the circularization of the BD's orbit, depriving it of any substantial heating from tidal forces.
        There is also the tidal quality factor $Q^\prime$ of the BD to consider, however, this is not directly measurable and extremely challenging to constrain. A recent study by \cite{Ferreira2026} indicates that $Q^\prime$ is higher in BDs than previously thought \citep[e.g. $10^6 < Q^\prime < 10^8$ and not $Q^\prime \gtrsim 10^{4.5}$ as estimated by][]{Beatty2018}, meaning that they are generally more resilient to deformation and the resulting internal temperature increase than giant planets, for example. Because BDs may be less susceptible to significant tidal heating, and only about six good candidates for tidal heating in the brown dwarf population exist based on theorized standards set by giant planets, it is likely that tidal heating is not a large contributor to the broader issue of radius inflation.
        
    \subsection{The Assumption of Shared Metallicity}\label{subsec:metal_assume}
        The key assumption we examine here is that the host star's [Fe/H] abundance is a reasonable approximation to the [M/H] abundance of the companion BD as a predictor of its radius, and only if the BD is a high enough mass above the core accretion threshold. We as a community assume this principally because the luminosity of the transiting brown dwarf is unknown due to the host star's brightness diluting any optical or infrared measurement taken for the brown dwarf, so the age, atmosphere, and metallicity of the brown dwarf are not directly observable. With age, there is relief in the reliable assumption that companion brown dwarfs are coeval with their host star, as the odds that a significant fraction of them were captured from free-floating states are low \citep[e.g.][]{CapturedPlanetProb}. 
    
        However, the mass threshold at which BDs turn from core accretion to a star-like formation process is poorly constrained. This could be theoretically possible at a few Jupiter masses or up to a few dozen Jupiter masses \citep[following from the conclusion in][that a $40\mj$ brown dwarf plausibly could form via core accretion]{Beatty2018}. This only makes the shared metallicity assumption between host star and BD all the more fraught with the fact that lower mass brown dwarfs that form through core accretion have a different composition from their host star, given that the circumstellar disk from which accretion takes place does not have the same composition as the molecular cloud that the host star originates from \citep{originsofhotjupiters}. 
       
       In cases where secondary eclipses are observed, it becomes possible to probe the atmospheres of a few brown dwarfs \citep{Siverd2012, Beatty2018, Frost2024, Larsen2025}. However, since such detections are limited to a small fraction of the population, our analysis does not consider the compositions and metallicity estimates from these. So, we are left with a loosely-constrained mass threshold above which we adopt a qualitatively shared metallicity between companion and host, ill-equipping us to address low-mass brown dwarf companions at all.

    \subsubsection{Metallicity as a Predictor of Radius}\label{subsec:pred_radius}
        With these considerations in hand, we apply the M26 models to the known transiting BD population with AFGK primary host stars (57 brown dwarfs) and a population of host stars whose ages are derived using MIST (38 brown dwarfs). To do this, we use a simple interpolator in {\tt Python} that interpolates between the mass, radius, age, and incident flux grids in the M26 substellar evolutionary models \cite{irradiationmodels}. We favor the M26 grids over the RDB as the range in incident flux covered by the M26 models covers the range in incident fluxes for the entire transiting BD population save for one long-period system (TOI-201c). Otherwise, a per-system application of the M26 or RDB models would be called for based on whether or not a transiting BD more resembles an isolated object (RDB models) or an irradiated object (M26). We confirm that the RDB and M26 models overlap and are consistent with each other to less than $1\sigma$ for predicting the radii of BDs receiving $\log_{10}({F}) \lesssim 7$ incident flux (consistent with what \cite{irradiationmodels} find). With the M26 model grids, we can closely approximate the mass, age, and incident flux while knowing from Figure \ref{fig:tidaldetachment} and \cite{Ferreira2026} that the effects of tidal heating are negligible for this population. 
    
        This leaves the BD metallicity as the largest unaccounted for factor and now we may test whether what, if any, correlation or direct proportionality exists for host to companion [Fe/H] to [M/H] using the M26 models as a testbed. The M26 models adopt a solar metallicity $\rm [M/H]=+0.0$, but the absolute metallicity for the chosen model framework matters less than the relative trend in behavior across the population. Since we can reasonably assert that the transiting BD population is comprises a range in [M/H], and we are testing the assumption that the unknown BD [M/H] values may be approximated by their host [Fe/H] values, we expect a monotonic trend in radius residuals ($\Delta R = R_{\rm obs} - R_{\rm M26}$) as a function of the host star [Fe/H] under said assumption. For BDs that have an $\rm [M/H]<+0.0$, we expect and have traditionally assumed that the M26 models would overestimate their radii, and vice versa for BDs that are metal-rich $\rm [M/H]>+0.0$. 
   
        \begin{figure}[ht]
            \centering
            \includegraphics[width=0.98\linewidth, trim={0.5cm 0.5cm 0.5cm 0.0cm}]{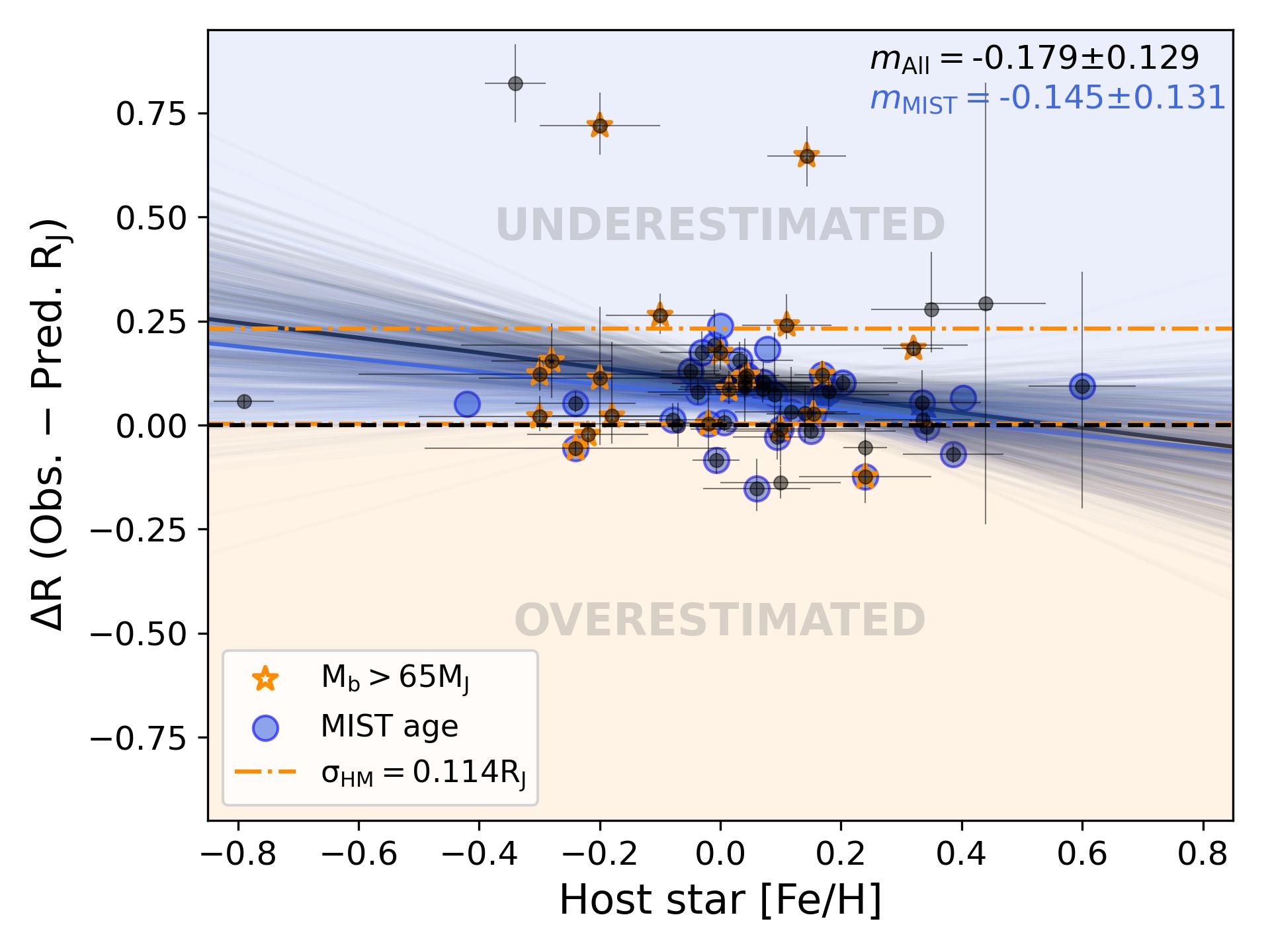}
               \caption{Residual plot showing the difference between predicted and observed transiting brown dwarf radii using the M26 \citep{irradiationmodels} models against host star metallicity [Fe/H] for 57 AFGK stars. The 38 systems with MIST-derived ages are shown in dark blue circles, including four M-dwarf systems since they have MIST-derived ages. The the blue line ($m_{\rm MIST}$) is the {\tt linmix} fit to these 38 systems. We include the dispersion on the residuals in radius for high-mass BDs $\sigma_{\rm HM}=0.114\rj$ (matching model predictions in Figure \ref{fig:age_radius}) in dash-dotted lines centered on their median residual value ($\Delta R_{\rm HM}= 0.117\rj$ and removing the 2 outliers that were $>3\sigma$ from this median).}
               \label{fig:metalresid}
           \end{figure}
 
        Figure \ref{fig:metalresid} shows the radius residuals between the M26 modeled radii and observed radii against the host star metallicity along with a linear fit using {\tt linmix} \citep{linmix}. The slopes for the systems with MIST-derived ages only ($m_{\rm MIST} = -0.145\pm 0.131$) and AFGK-hosted BDs ($m_{\rm All} = -0.179\pm 0.129$) are also shown. From this, we see:
        \begin{enumerate}
            \item A substantial fraction of BDs have their radii underestimated with respect to model predictions (though nearly all are within $3\sigma$ agreement in radius with M26).
            \item The M26 models do not show a monotonic trend in $\Delta R$ vs. [Fe/H] in the direction we would expect were the shared host--companion metallicity assumption true, not even for the higher-mass BDs; we would traditionally expect a trend line with a positive slope if this were true but instead, we find a negative or zero (at the $1.6\sigma$ level) slope.
        \end{enumerate}

        Consequently, the radius residuals in Figure \ref{fig:metalresid} do not provide strong support for the assumption that the metallicity of the host star is a reliable proxy for the metallicity of its brown dwarf companion for the purposes of predicting its radius. Table \ref{tab:results} shows the observed and predicted radii from M26 used here (the RDB predicted radii are also given for context).
        
        We draw a similar conclusion for the MIST-only results where the slope for brown dwarf radius residuals with host star metallicity is consistent with zero. This conclusion aligns with the results from \cite{Beatty2026} for their sample of 31 brown dwarfs (inclusive of M-dwarf systems) and broadly with the findings of \cite{Mehrotra2026} who use a sample of 85 brown dwarfs and low-mass stellar companions; both studies also show a radius residual slope consistent with zero.
        
        When we look at the high-mass BDs ($M_b > 65\mj$), where we can confidently expect the companions and hosts to form via star-like formation channels and, importantly, where the radius dispersion is theorized to be largest across metal-poor to metal-rich objects (Figure \ref{fig:age_radius}), the radius dispersion is $\sigma_{\rm HM}=0.114\rj$. Despite the ever looming issue of radius inflation, this spread is consistent with the radius dispersion theorized in frameworks from \cite{Diamondback} and \cite{Bobcat}.

\section{Discussion}\label{sec:discuss}
    From this analysis of the connection between brown dwarf metallicity and radius evolution, we find that \textit{transiting brown dwarf radius variation at a given mass and age is not obviously predictable via the metallicity of its host star.} We quantitatively draw this conclusion based on the slope sign of the data in Figure \ref{fig:metalresid} being negative, or most conservatively, consistent with zero, instead of positive. This holds even for high-mass brown dwarfs presumably past the mass threshold for which core accretion is possible and reliably differentiating BD and host metallicities.

    To review the logic for this conclusion:
    \begin{itemize}
        \item Any given brown dwarf will have a larger radius at a larger [M/H] value or a smaller radius at a smaller [M/H] with all other radius-influencing factors being equal (esepcially mass, age, and incident flux)
        \item Astronomers commonly assign the brown dwarf's unknown [M/H] based on a positively scaling, albeit vague, relationship with the host star's [Fe/H] following the assumption that the star's [Fe/H] will approximate the brown dwarf's [Fe/H]
        \item This scaling between [M/H] of the brown dwarf and the [Fe/H] of the host star only holds for brown dwarfs of sufficiently high mass or high mass ratio; this mass is typically adopted to be roughly $40\mj$, but for disconnected and disputed reasons \citep[e.g. the $42.5\mj$ limit from][]{MaGe2014}
        \item The translation from the brown dwarf's assumed [Fe/H] to the brown dwarf's [M/H] relies on an analogous logic to that applied to sunlike stars with stellar [Fe/H] measurements used to anchor the star's [M/H] \citep[e.g.][]{Salaris1993, VandenBerg2000, Dotter2008}, even though ultracool dwarf [Fe/H] values are difficult to pin down given their degeneracies with age, $\log{g}$, and other molecular species \citep{Mann2014}.
    \end{itemize} 

   Given our findings, there is a breakdown in the logic---or simply missing physics in the models---regarding either or both: the connection between a host star's and brown dwarf's metallicity, and the accuracy to which a brown dwarf's metallicity may be leveraged to predict its radius. This logic and the assumptions derived from it result in new discoveries of transiting BDs erroneously, we find, attributing anomalous radii with deviations in the BD's unknown [M/H] from solar, sometimes in step with the host star's [Fe/H] \citep[e.g.][]{Carmichael2022, Larsen2025}.
    
    However, we do find that the degree of dispersion in radius for brown dwarfs as predicted by theory (10-15\% beyond 1 Gyr) likely as a result of variation in [M/H] is self-consistent, meaning that this radius dispersion is reproduced across the transiting BD population \citep[as also shown by][]{Beatty2026}. We now further scrutinize this BD radius dispersion phenomenon for other radius-influencing factors not captured by the RDB or M26 models, or discussed in recent works like \cite{Mehrotra2026} and \cite{Beatty2026}.

    \subsection{Radius: Interplay between residual tidal heating, clouds, irradiation}\label{subsec:discuss_rad}
        Does heavy irradiation enhance or suppress the effects of metallicity and clouds on radius? The M26 models do well to capture the effect of irradiation \textit{directly} on the radius, but the models explicitly avoid calculating the secondary effects on cloud and aerosol formation. This means that an irradiated brown dwarf will be larger if only affected by the increase incident flux, but if the extra heating changes its atmospheric aerosol and cloud chemistry \citep[as explored in][]{Ohno2020, Steinrueck2023}, then the inflationary effect may be countered. That said, the interplay between bulk metallicity [M/H] and clouds and aerosols in intensely irradiated atmospheres is not known, which should give further pause to any perceived connection between this [M/H] to host star [Fe/H].
    
        An additional source of input energy and possible radius inaccuracy in transiting BDs is residual tidal heating. Despite up to 40\% of transiting BDs being observed in present-day eccentric orbits, the recent evidence presented by \cite{Ferreira2026} indicates that transiting BDs do not dissipate tidal heating very efficiently due to their relatively high tidal quality factors ($Q^\prime \approx 10^8$). However, if we entertain that a majority of BDs instead have a low $Q^\prime \gtrsim10^6$, then only about 7 of sample of 57 that we closely examine would qualify as being plausibly tidally heated (the eccentric systems in Figure \ref{fig:tidaldetachment} with $a/R_\star\lesssim 10$). Altogether this implies that tidal heating does not drive the widespread radius inflation seen in this population nor does it play a significant factor in skewing age--radius model predictions in Section \ref{subsec:pred_radius} and Figure \ref{fig:metalresid} analysis.

    \subsection{Metallicity: Mass boundary and present vs. initial composition}\label{subsec:discuss_met}
        A core pillar of the logic investigated in this work is that sufficiently massive companion brown dwarfs form directly from the material as their host star. What ``sufficiently massive'' entails is not entirely clear from an empirical standpoint. Works from the past decade estimate $\sim40\mj$ \citep{MaGe2014, Beatty2018}, a more recent work finds $27\mj$ to be an inflection point \citep[but only for widely-separated BD companions;][]{Giacalone2026}, and more conventional definitions allow for objects as low as 4-10$\mj$ \citep{KratterLodato2016, Teske2024}. 

        Directly related to this question of a mass ``break point'' from planet-like to star-like formation is how each respective formation mechanism contributes to the divergence between the brown dwarf and the host star's metallicity despite the assumption that they share the same initial creation material. For brown dwarfs that form through core accretion, there is a question of how brown dwarf mass interacts with accretion of disk material during inward migration. This question is further distilled into a drive to understand if the migration is highly dynamic or not and whether the orbital plane of the BD is well-aligned with the disk around the star \citep[as explored in][]{Rusznak2025, Carmichael2026}. Core accretion as a formation mechanism invites a change in the composition of the brown dwarf with respect to its host star at or very near the time of formation. The magnitude of this compositional change depends on the mass of the brown dwarf, effecting the accretion rate, but also the mass proportion of disk-accreted material to the birth material of the brown dwarf. The interplay between the amount and impact of the accreted material and the brown dwarf's primordial atmosphere remains poorly understood for transiting BDs. 
        
    For the brown dwarfs beyond the mass threshold for planet-like formation-  which account for approximately 42\% of the overall population at masses $>65\mj$, gravitational instability is a likely formation mechanism. These objects are thought to form from the same molecular cloud as their host stars, but differences in their subsequent nuclear evolution may contribute to the development of compositional and metallicity differences between the two objects. While the host star sustains hydrogen fusion over hundreds of millions to billions of years, the brown dwarf undergoes a comparatively brief period of deuterium fusion, typically lasting less than a few hundred million years. These distinct fusion processes, which involve different nuclear reactions and operate over vastly different timescales, may influence the chemical evolution of each object and contribute to differences in their evolved compositions. Consequently, even if the two objects initially formed from material of similar composition, their subsequent evolution may contribute to differences in their more matured metallicities. 

        We recommend that until our understanding improves, we as a community give more or equal consideration to these other factors besides the bulk brown dwarf [M/H] metallicity to explain radius discrepancies between substellar models and newly discovered transiting brown dwarfs. There is no sufficiently compelling evidence that bulk metallicity alone adequately explains radius deviations of models from data with the \cite{irradiationmodels} models and known transiting brown dwarf population.

\section{Future directions for improvement}
    Future studies would benefit from exploring the roles of missing atmospheric physics, which could include how long residual tidal heating persists once the brown dwarf's orbit circularizes, and on the role M-dwarf host stars play. We largely ignore the role of M-dwarf host stars in this work due to their often unreliable age and radius estimates, but additional complicating factors exist, such as the energy budget input to the brown dwarf from M-dwarf flare events. In addition and related to this, using a uniformly-analyzed sample of parameters would be the most useful next action to take in mitigating any potential offsets between different analysis tools. Such a step would be to treat all 57 AFGK stars in the full compiled sample here with the same set of isochrones to estimate both ages and [Fe/H] values.

    We should also leverage JWST, CHEOPS \citep{CHEOPS}, and \textit{Ariel} \citep{Ariel} to directly measure the atmospheres of transiting brown dwarfs in secondary eclipse; the examples where this has been done \citep{Beatty2018, Parviainen2022} thus far have yielded profound, if not provocative, claims in the boundaries between planets and stars and we should seek to continue to explore these divides further.

\begin{acknowledgments}
TWC is supported by an NSF MPS-Ascend Postdoctoral Fellowship under award 2316566.
\end{acknowledgments}

\bibliography{citations}{}

@ARTICLE{Burrows2011,
       author = {{Burrows}, Adam and {Heng}, Kevin and {Nampaisarn}, Thane},
        title = "{The Dependence of Brown Dwarf Radii on Atmospheric Metallicity and Clouds: Theory and Comparison with Observations}",
      journal = {\apj},
         year = 2011,
        month = jul,
       volume = {736},
       number = {1},
          eid = {47},
        pages = {47},
          doi = {10.1088/0004-637X/736/1/47},
archivePrefix = {arXiv},
       eprint = {1102.3922},
 primaryClass = {astro-ph.SR},
       adsurl = {https://ui.adsabs.harvard.edu/abs/2011ApJ...736...47B}
}

@article{ Spiegel,
author = { David S. Spiegel and Adam Burrows and John A. Milsom },
title = { The Deuterium-Burning Mass Limit for Brown Dwarfs and Giant Planets },
eprint = { Arxiv:1008.5150v2 },
journal = { The Astrophysical Journal },
volume = { 727 },
pages = { 57 },
year = { 2010 },
url = { https://arxiv.org/abs/1008.5150 },
}

@ARTICLE{Diamondback,
       author = {{Morley}, Caroline V. and {Mukherjee}, Sagnick and {Marley}, Mark S. and {Fortney}, Jonathan J. and {Visscher}, Channon and {Lupu}, Roxana and {Gharib-Nezhad}, Ehsan and {Thorngren}, Daniel and {Freedman}, Richard and {Batalha}, Natasha},
        title = "{The Sonora Substellar Atmosphere Models. III. Diamondback: Atmospheric Properties, Spectra, and Evolution for Warm Cloudy Substellar Objects}",
      journal = {\apj},
         year = 2024,
        month = nov,
       volume = {975},
       number = {1},
          eid = {59},
        pages = {59},
          doi = {10.3847/1538-4357/ad71d5},
archivePrefix = {arXiv},
       eprint = {2402.00758},
 primaryClass = {astro-ph.SR},
       adsurl = {https://ui.adsabs.harvard.edu/abs/2024ApJ...975...59M}
}

@ARTICLE{RedDiamondback,
       author = {{Davis}, C. Evan and {Fortney}, Jonathan J. and {Iyer}, Aishwarya and {Mukherjee}, Sagnick and {Morley}, Caroline V. and {Marley}, Mark S. and {Line}, Michael and {Muirhead}, Philip S.},
        title = "{The Sonora Substellar Atmosphere Models. VI. Red Diamondback: Extending Diamondback with SPHINX for Brown Dwarf Early Evolution}",
      journal = {\apj},
         year = 2025,
        month = dec,
       volume = {994},
       number = {2},
          eid = {198},
        pages = {198},
          doi = {10.3847/1538-4357/ae1015},
archivePrefix = {arXiv},
       eprint = {2510.08694},
 primaryClass = {astro-ph.SR},
       adsurl = {https://ui.adsabs.harvard.edu/abs/2025ApJ...994..198D}
}

@ARTICLE{Phillips2020,
       author = {{Phillips}, M.~W. and {Tremblin}, P. and {Baraffe}, I. and {Chabrier}, G. and {Allard}, N.~F. and {Spiegelman}, F. and {Goyal}, J.~M. and {Drummond}, B. and {H{\'e}brard}, E.},
        title = "{A new set of atmosphere and evolution models for cool T-Y brown dwarfs and giant exoplanets}",
      journal = {\aap},
         year = 2020,
        month = may,
       volume = {637},
          eid = {A38},
        pages = {A38},
          doi = {10.1051/0004-6361/201937381},
archivePrefix = {arXiv},
       eprint = {2003.13717},
 primaryClass = {astro-ph.SR},
       adsurl = {https://ui.adsabs.harvard.edu/abs/2020A&A...637A..38P}
}

@article{JoseCaballero,
author = { Jose A. Caballero },
title = { A review on substellar objects beyond the deuterium burning mass limit: planets, brown dwarfs or what? },
eprint = { Arxiv:1808.07798v1 },
year = { 2018 },
url = { https://arxiv.org/abs/1808.07798 },
}

@article{Larsen2025,
       author = {{Larsen}, Alexander and {Swaby}, Tera N. and {Kobulnicky}, Henry A. and {Ca{\~n}as}, Caleb I. and {Kanodia}, Shubham and {Libby-Roberts}, Jessica and {Monson}, Andrew and {Gupta}, Arvind F. and {Cochran}, William and {Mahadevan}, Suvrath and {Bender}, Chad and {Diddams}, Scott A. and {Halverson}, Samuel and {Lin}, Andrea S.~J. and {Moe}, Maxwell and {Ninan}, Joe and {Robertson}, Paul and {Roy}, Arpita and {Schwab}, Christian and {Stefansson}, Gudmundur},
        title = "{Searching for GEMS: Discovery and Characterization of Two Brown Dwarfs Around M Dwarfs}",
      journal = {\aj},
         year = 2025,
        month = may,
       volume = {169},
       number = {5},
          eid = {246},
        pages = {246},
          doi = {10.3847/1538-3881/adbb54},
archivePrefix = {arXiv},
       eprint = {2501.16554},
 primaryClass = {astro-ph.EP},
       adsurl = {https://ui.adsabs.harvard.edu/abs/2025AJ....169..246L}
}

@article{ thetheoryburrows,
author = { Adam Burrows and W. B. Hubbard and J. I. Lunine and James Liebert },
title = { The Theory of Brown Dwarfs and Extrasolar Giant Planets },
eprint = { Arxiv:astro-ph/0103383v1 },
journal = { Reviews of Modern Physics },
volume = { 73 },
pages = { 719-765 },
year = { 2001 },
url = { https://arxiv.org/abs/astro-ph/0103383 },
}

@ARTICLE{Carmichael2020,
       author = {{Carmichael}, Theron W. and {Quinn}, Samuel N. and {Mustill}, Alexander J. and {Huang}, Chelsea and {Zhou}, George and {Persson}, Carina M. and {Nielsen}, Louise D. and {Collins}, Karen A. and {Ziegler}, Carl and {Collins}, Kevin I. and {Rodriguez}, Joseph E. and {Shporer}, Avi and {Brahm}, Rafael and {Mann}, Andrew W. and {Bouchy}, Francois and {Fridlund}, Malcolm and {Stassun}, Keivan G. and {Hellier}, Coel and {Seidel}, Julia V. and {Stalport}, Manu and {Udry}, Stephane and {Pepe}, Francesco and {Ireland}, Michael and {{\v{Z}}erjal}, Maru{\v{s}}a and {Brice{\~n}o}, C{\'e}sar and {Law}, Nicholas and {Jord{\'a}n}, Andr{\'e}s and {Espinoza}, N{\'e}stor and {Henning}, Thomas and {Sarkis}, Paula and {Latham}, David W.},
        title = "{Two Intermediate-mass Transiting Brown Dwarfs from the TESS Mission}",
      journal = {\aj},
         year = 2020,
        month = jul,
       volume = {160},
       number = {1},
          eid = {53},
        pages = {53},
          doi = {10.3847/1538-3881/ab9b84},
archivePrefix = {arXiv},
       eprint = {2002.01943},
 primaryClass = {astro-ph.SR},
       adsurl = {https://ui.adsabs.harvard.edu/abs/2020AJ....160...53C}
}

@ARTICLE{Carmichael2026,
       author = {{Carmichael}, Theron W. and {Giacalone}, Steven and {Vowell}, Noah and {Huber}, Daniel and {Wang}, Xian-Yu and {Bossett}, Malik and {Handley}, Luke and {Householder}, Aaron and {Li}, Yaguang and {Fulton}, Benjamin J. and {Howard}, Andrew W. and {Isaacson}, Howard and {Halverson}, Samuel and {Roy}, Arpita},
        title = "{The OATMEAL Survey. II. The 3D Spin─Orbit Obliquity of an Eccentric Transiting Brown Dwarf in the Ruprecht 147 Open Cluster}",
      journal = {\aj},
         year = 2026,
        month = jan,
       volume = {171},
       number = {1},
          eid = {12},
        pages = {12},
          doi = {10.3847/1538-3881/ae19e8},
archivePrefix = {arXiv},
       eprint = {2506.18971},
 primaryClass = {astro-ph.EP},
       adsurl = {https://ui.adsabs.harvard.edu/abs/2026AJ....171...12C}
}

@article{ originsofhotjupiters,
author = { Rebekah I. Dawson and John Asher Johnson },
title = { Origins of Hot Jupiters },
eprint = { Arxiv:1801.06117v1 },
journal = { Annual Review of Astronomy and Astrophysics },
volume = { 56 },
pages = { 175 },
year = { 2018 },
month = { 9 },
url = { https://arxiv.org/abs/1801.06117 },
}

@ARTICLE{Frost2024,
       author = {{Frost}, William and {Albert}, Lo{\"\i}c and {Doyon}, Ren{\'e} and {Gagn{\'e}}, Jonathan and {Montet}, Benjamin T. and {Fontanive}, Cl{\'e}mence and {Artigau}, {\'E}tienne and {Johnson}, John Asher and {Edwards}, Billy and {Benneke}, Bj{\"o}rn},
        title = "{Revisiting Physical Parameters of the Benchmark Brown Dwarf LHS 6343 C through a Hubble Space Telescope/WFC3 Secondary-eclipse Observation}",
      journal = {\apj},
         year = 2024,
        month = sep,
       volume = {972},
       number = {2},
          eid = {199},
        pages = {199},
          doi = {10.3847/1538-4357/ad5da7},
archivePrefix = {arXiv},
       eprint = {2408.05173},
 primaryClass = {astro-ph.SR},
       adsurl = {https://ui.adsabs.harvard.edu/abs/2024ApJ...972..199F}
}

@ARTICLE{Bobcat,
       author = {{Marley}, Mark S. and {Saumon}, Didier and {Visscher}, Channon and {Lupu}, Roxana and {Freedman}, Richard and {Morley}, Caroline and {Fortney}, Jonathan J. and {Seay}, Christopher and {Smith}, Adam J.~R.~W. and {Teal}, D.~J. and {Wang}, Ruoyan},
        title = "{The Sonora Brown Dwarf Atmosphere and Evolution Models. I. Model Description and Application to Cloudless Atmospheres in Rainout Chemical Equilibrium}",
      journal = {\apj},
         year = 2021,
        month = oct,
       volume = {920},
       number = {2},
          eid = {85},
        pages = {85},
          doi = {10.3847/1538-4357/ac141d},
archivePrefix = {arXiv},
       eprint = {2107.07434},
 primaryClass = {astro-ph.SR},
       adsurl = {https://ui.adsabs.harvard.edu/abs/2021ApJ...920...85M}
}

@ARTICLE{CapturedPlanetProb,
       author = {{Yu}, Fangyuan and {Lai}, Dong},
        title = "{Free-floating Planets, Survivor Planets, Captured Planets, and Binary Planets from Stellar Flybys}",
      journal = {\apj},
         year = 2024,
        month = jul,
       volume = {970},
       number = {1},
          eid = {97},
        pages = {97},
          doi = {10.3847/1538-4357/ad4f81},
archivePrefix = {arXiv},
       eprint = {2403.07224},
 primaryClass = {astro-ph.EP},
       adsurl = {https://ui.adsabs.harvard.edu/abs/2024ApJ...970...97Y}
}

@ARTICLE{TidalHeating,
       author = {{Yu}, Hang and {Dai}, Fei},
        title = "{Are WASP-107-like Systems Consistent with High-eccentricity Migration?}",
      journal = {\apj},
         year = 2024,
        month = sep,
       volume = {972},
       number = {2},
          eid = {159},
        pages = {159},
          doi = {10.3847/1538-4357/ad5ffb},
archivePrefix = {arXiv},
       eprint = {2406.00187},
 primaryClass = {astro-ph.EP},
       adsurl = {https://ui.adsabs.harvard.edu/abs/2024ApJ...972..159Y}
}

@ARTICLE{Rice2022,
       author = {{Rice}, Malena and {Wang}, Songhu and {Wang}, Xian-Yu and {Stef{\'a}nsson}, Gu{\dj}mundur and {Isaacson}, Howard and {Howard}, Andrew W. and {Logsdon}, Sarah E. and {Schweiker}, Heidi and {Dai}, Fei and {Brinkman}, Casey and {Giacalone}, Steven and {Holcomb}, Rae},
        title = "{A Tendency Toward Alignment in Single-star Warm-Jupiter Systems}",
      journal = {\aj},
         year = 2022,
        month = sep,
       volume = {164},
       number = {3},
          eid = {104},
        pages = {104},
          doi = {10.3847/1538-3881/ac8153},
archivePrefix = {arXiv},
       eprint = {2207.06511},
 primaryClass = {astro-ph.EP},
       adsurl = {https://ui.adsabs.harvard.edu/abs/2022AJ....164..104R}
}

@ARTICLE{Psaridi2022,
       author = {{Psaridi}, Angelica and {Bouchy}, Fran{\c{c}}ois and {Lendl}, Monika and {Grieves}, Nolan and {Stassun}, Keivan G. and {Carmichael}, Theron and {Gill}, Samuel and {Pe{\~n}a Rojas}, Pablo A. and {Gan}, Tianjun and {Shporer}, Avi and {Bieryla}, Allyson and {Brahm}, Rafael and {Christiansen}, Jessie L. and {Crossfield}, Ian J.~M. and {Galland}, Franck and {Hooton}, Matthew J. and {Jenkins}, Jon M. and {Jenkins}, James S. and {Latham}, David W. and {Lund}, Michael B. and {Rodriguez}, Joseph E. and {Ting}, Eric B. and {Udry}, St{\'e}phane and {Ulmer-Moll}, Sol{\`e}ne and {Wittenmyer}, Robert A. and {Zhang}, Yanzhe and {Zhou}, George and {Addison}, Brett and {Cointepas}, Marion and {Collins}, Karen A. and {Collins}, Kevin I. and {Deline}, Adrien and {Dressing}, Courtney D. and {Evans}, Phil and {Giacalone}, Steven and {Heitzmann}, Alexis and {Mireles}, Ismael and {Mounzer}, Dany and {Otegi}, Jon and {Radford}, Don J. and {Rudat}, Alexander and {Schlieder}, Joshua E. and {Schwarz}, Richard P. and {Srdoc}, Gregor and {Stockdale}, Chris and {Suarez}, Olga and {Wright}, Duncan J. and {Zhao}, Yinan},
        title = "{Three new brown dwarfs and a massive hot Jupiter revealed by TESS around early-type stars}",
      journal = {\aap},
         year = 2022,
        month = aug,
       volume = {664},
          eid = {A94},
        pages = {A94},
          doi = {10.1051/0004-6361/202243454},
archivePrefix = {arXiv},
       eprint = {2205.10854},
 primaryClass = {astro-ph.EP},
       adsurl = {https://ui.adsabs.harvard.edu/abs/2022A&A...664A..94P}
}

@ARTICLE{Zhou2019,
       author = {{Zhou}, G. and {Bakos}, G. {\'A}. and {Bayliss}, D. and {Bento}, J. and {Bhatti}, W. and {Brahm}, R. and {Csubry}, Z. and {Espinoza}, N. and {Hartman}, J.~D. and {Henning}, T. and {Jord{\'a}n}, A. and {Mancini}, L. and {Penev}, K. and {Rabus}, M. and {Sarkis}, P. and {Suc}, V. and {de Val-Borro}, M. and {Rodriguez}, J.~E. and {Osip}, D. and {Kedziora-Chudczer}, L. and {Bailey}, J. and {Tinney}, C.~G. and {Durkan}, S. and {L{\'a}z{\'a}r}, J. and {Papp}, I. and {S{\'a}ri}, P.},
        title = "{HATS-70b: A 13 MJ Brown Dwarf Transiting an A Star}",
      journal = {\aj},
         year = 2019,
        month = jan,
       volume = {157},
       number = {1},
          eid = {31},
        pages = {31},
          doi = {10.3847/1538-3881/aaf1bb},
archivePrefix = {arXiv},
       eprint = {1811.06925},
 primaryClass = {astro-ph.EP},
       adsurl = {https://ui.adsabs.harvard.edu/abs/2019AJ....157...31Z}
}

@ARTICLE{Page2024,
       author = {{Page}, Emma and {Pepper}, Joshua and {Wright}, Duncan and {Rodriguez}, Joseph E. and {Wittenmyer}, Robert A. and {Kane}, Stephen R. and {Addison}, Brett and {Bedding}, Timothy and {Bowler}, Brendan P. and {Barclay}, Thomas and {Collins}, Karen A. and {Evans}, Phil and {Horner}, Jonathan and {Jensen}, Eric L.~N. and {Johnson}, Marshall C. and {Kielkopf}, John and {Mireles}, Ismael and {Plavchan}, Peter and {Quinn}, Samuel N. and {Seager}, S. and {Shporer}, Avi and {Stassun}, Keivan G. and {Striegel}, Stephanie and {Winn}, Joshua N. and {Zhou}, George and {Ziegler}, Carl},
        title = "{TOI-1994b: A Low-mass Eccentric Brown Dwarf Transiting A Subgiant Star}",
      journal = {\aj},
         year = 2024,
        month = mar,
       volume = {167},
       number = {3},
          eid = {109},
        pages = {109},
          doi = {10.3847/1538-3881/ad1a18},
archivePrefix = {arXiv},
       eprint = {2305.08836},
 primaryClass = {astro-ph.SR},
       adsurl = {https://ui.adsabs.harvard.edu/abs/2024AJ....167..109P}
}

@ARTICLE{DemorySeager2011,
       author = {{Demory}, Brice-Olivier and {Seager}, Sara},
        title = "{Lack of Inflated Radii for Kepler Giant Planet Candidates Receiving Modest Stellar Irradiation}",
      journal = {\apjs},
         year = 2011,
        month = nov,
       volume = {197},
       number = {1},
          eid = {12},
        pages = {12},
          doi = {10.1088/0067-0049/197/1/12},
archivePrefix = {arXiv},
       eprint = {1110.6180},
 primaryClass = {astro-ph.EP},
       adsurl = {https://ui.adsabs.harvard.edu/abs/2011ApJS..197...12D}
}

@ARTICLE{Vowell2025,
       author = {{Vowell}, Noah and {Rodriguez}, Joseph E. and {Latham}, David W. and {Quinn}, Samuel N. and {Schulte}, Jack and {Eastman}, Jason D. and {Bieryla}, Allyson and {Barkaoui}, Khalid and {Ciardi}, David R. and {Collins}, Karen A. and {Girardin}, Eric and {H{\'e}brard}, Guillaume and {Heldridge}, Elisabeth and {Jafariyazani}, Marziye and {Kotten}, Brooke and {Mancini}, Luigi and {Murgas}, Felipe and {Narita}, Norio and {Radford}, D.~J. and {Relles}, Howard M. and {Shporer}, Avi and {Soares-Furtado}, Melinda and {Strakhov}, Ivan A. and {Ziegler}, Carl and {Boisse}, Isabelle and {Brice{\~n}o}, C{\'e}sar and {Calkins}, Michael L. and {Clark}, Catherine A. and {Collins}, Kevin I. and {de Leon}, Jerome and {Esquerdo}, Gilbert A. and {Fajardo-Acosta}, Sergio B. and {Forveille}, Thierry and {Fukui}, Akihiko and {Watkins}, Cristilyn N. and {He}, Ruixuan and {Heidari}, Neda and {Horne}, Keith and {Jenkins}, Jon M. and {Mann}, Andrew W. and {Naponiello}, Luca and {Palle}, Enric and {Schwarz}, Richard P. and {Seager}, S. and {Southworth}, John and {Srdoc}, Gregor and {Swift}, Jonathan J. and {Winn}, Joshua N.},
        title = "{Eleven New Transiting Brown Dwarfs and Very-low-mass Stars from TESS}",
      journal = {\aj},
         year = 2025,
        month = aug,
       volume = {170},
       number = {2},
          eid = {68},
        pages = {68},
          doi = {10.3847/1538-3881/addd17},
archivePrefix = {arXiv},
       eprint = {2501.09795},
 primaryClass = {astro-ph.EP},
       adsurl = {https://ui.adsabs.harvard.edu/abs/2025AJ....170...68V}
}

@ARTICLE{Khandelwal2023,
       author = {{Khandelwal}, Akanksha and {Sharma}, Rishikesh and {Chakraborty}, Abhijit and {Chaturvedi}, Priyanka and {Ulmer-Moll}, Sol{\`e}ne and {Ciardi}, David R. and {Boyle}, Andrew W. and {Baliwal}, Sanjay and {Bieryla}, Allyson and {Latham}, David W. and {Prasad}, Neelam J.~S.~S.~V. and {Nayak}, Ashirbad and {Lendl}, Monika and {Mordasini}, Christoph},
        title = "{Discovery of a massive giant planet with extreme density around the sub-giant star TOI-4603}",
      journal = {\aap},
         year = 2023,
        month = apr,
       volume = {672},
          eid = {L7},
        pages = {L7},
          doi = {10.1051/0004-6361/202245608},
archivePrefix = {arXiv},
       eprint = {2303.11841},
 primaryClass = {astro-ph.EP},
       adsurl = {https://ui.adsabs.harvard.edu/abs/2023A&A...672L...7K}
}

@ARTICLE{Persson2019,
       author = {{Persson}, Carina M. and {Csizmadia}, Szil{\'a}rd and {Mustill}, Alexander J. and {Fridlund}, Malcolm and {Hatzes}, Artie P. and {Nowak}, Grzegorz and {Georgieva}, Iskra and {Gandolfi}, Davide and {Davies}, Melvyn B. and {Livingston}, John H. and {Palle}, Enric and {Monta{\~n}es Rodr{\'\i}guez}, Pilar and {Endl}, Michael and {Hirano}, Teruyuki and {Prieto-Arranz}, Jorge and {Korth}, Judith and {Grziwa}, Sascha and {Esposito}, Massimiliano and {Albrecht}, Simon and {Johnson}, Marshall C. and {Barrag{\'a}n}, Oscar and {Parviainen}, Hannu and {Van Eylen}, Vincent and {Alonso Sobrino}, Roi and {Beck}, Paul G. and {Cabrera}, Juan and {Carleo}, Ilaria and {Cochran}, William D. and {Dai}, Fei and {Deeg}, Hans J. and {de Leon}, Jerome P. and {Eigm{\"u}ller}, Philipp and {Erikson}, Anders and {Fukui}, Akai and {Gonz{\'a}lez-Cuesta}, Luc{\'\i}a and {Guenther}, Eike W. and {Hidalgo}, Diego and {Hjorth}, Maria and {Kabath}, Petr and {Knudstrup}, Emil and {Kusakabe}, Nobuhiko and {Lam}, Kristine W.~F. and {Lund}, Mikkel N. and {Luque}, Rafael and {Mathur}, Savita and {Murgas}, Felipe and {Narita}, Norio and {Nespral}, David and {Niraula}, Prajwal and {Olofsson}, A.~O. Henrik and {P{\"a}tzold}, Martin and {Rauer}, Heike and {Redfield}, Seth and {Ribas}, Ignasi and {Skarka}, Marek and {Smith}, Alexis M.~S. and {Subjak}, Jan and {Tamura}, Motohide},
        title = "{Greening of the brown-dwarf desert. EPIC 212036875b: a 51 M$_{J}$ object in a 5-day orbit around an F7 V star}",
      journal = {\aap},
         year = 2019,
        month = aug,
       volume = {628},
          eid = {A64},
        pages = {A64},
          doi = {10.1051/0004-6361/201935505},
archivePrefix = {arXiv},
       eprint = {1906.05048},
 primaryClass = {astro-ph.EP},
       adsurl = {https://ui.adsabs.harvard.edu/abs/2019A&A...628A..64P}
}

@ARTICLE{2MASS,
       author = {{Skrutskie}, M.~F. and {Cutri}, R.~M. and {Stiening}, R. and
         {Weinberg}, M.~D. and {Schneider}, S. and {Carpenter}, J.~M. and
         {Beichman}, C. and {Capps}, R. and {Chester}, T. and {Elias}, J. and
         {Huchra}, J. and {Liebert}, J. and {Lonsdale}, C. and {Monet}, D.~G. and
         {Price}, S. and {Seitzer}, P. and {Jarrett}, T. and
         {Kirkpatrick}, J.~D. and {Gizis}, J.~E. and {Howard}, E. and
         {Evans}, T. and {Fowler}, J. and {Fullmer}, L. and {Hurt}, R. and
         {Light}, R. and {Kopan}, E.~L. and {Marsh}, K.~A. and
         {McCallon}, H.~L. and {Tam}, R. and {Van Dyk}, S. and {Wheelock}, S.},
        title = "{The Two Micron All Sky Survey (2MASS)}",
      journal = {\aj},
         year = 2006,
        month = feb,
       volume = {131},
       number = {2},
        pages = {1163-1183},
          doi = {10.1086/498708},
       adsurl = {https://ui.adsabs.harvard.edu/abs/2006AJ....131.1163S}
}

@ARTICLE{WISE,
       author = {{Wright}, Edward L. and {Eisenhardt}, Peter R.~M. and {Mainzer}, Amy K. and
         {Ressler}, Michael E. and {Cutri}, Roc M. and {Jarrett}, Thomas and
         {Kirkpatrick}, J. Davy and {Padgett}, Deborah and
         {McMillan}, Robert S. and {Skrutskie}, Michael and {Stanford}, S.~A. and
         {Cohen}, Martin and {Walker}, Russell G. and {Mather}, John C. and
         {Leisawitz}, David and {Gautier}, Thomas N., III and {McLean}, Ian and
         {Benford}, Dominic and {Lonsdale}, Carol J. and {Blain}, Andrew and
         {Mendez}, Bryan and {Irace}, William R. and {Duval}, Valerie and
         {Liu}, Fengchuan and {Royer}, Don and {Heinrichsen}, Ingolf and
         {Howard}, Joan and {Shannon}, Mark and {Kendall}, Martha and
         {Walsh}, Amy L. and {Larsen}, Mark and {Cardon}, Joel G. and
         {Schick}, Scott and {Schwalm}, Mark and {Abid}, Mohamed and
         {Fabinsky}, Beth and {Naes}, Larry and {Tsai}, Chao-Wei},
        title = "{The Wide-field Infrared Survey Explorer (WISE): Mission Description and Initial On-orbit Performance}",
      journal = {\aj},
         year = 2010,
        month = dec,
       volume = {140},
       number = {6},
        pages = {1868-1881},
          doi = {10.1088/0004-6256/140/6/1868},
archivePrefix = {arXiv},
       eprint = {1008.0031},
 primaryClass = {astro-ph.IM},
       adsurl = {https://ui.adsabs.harvard.edu/abs/2010AJ....140.1868W}
}

@ARTICLE{gaia,
       author = {{Gaia Collaboration} and {Vallenari}, A. and {Brown}, A.~G.~A. and {Prusti}, T. and {de Bruijne}, J.~H.~J. and {Arenou}, F. and {Babusiaux}, C. and {Biermann}, M. and {Creevey}, O.~L. and {Ducourant}, C. and {Evans}, D.~W. and {Eyer}, L. and {Guerra}, R. and {Hutton}, A. and {Jordi}, C. and {Klioner}, S.~A. and {Lammers}, U.~L. and {Lindegren}, L. and {Luri}, X. and {Mignard}, F. and {Panem}, C. and {Pourbaix}, D. and {Randich}, S. and {Sartoretti}, P. and {Soubiran}, C. and {Tanga}, P. and {Walton}, N.~A. and {Bailer-Jones}, C.~A.~L. and {Bastian}, U. and {Drimmel}, R. and {Jansen}, F. and {Katz}, D. and {Lattanzi}, M.~G. and {van Leeuwen}, F. and {Bakker}, J. and {Cacciari}, C. and {Casta{\~n}eda}, J. and {De Angeli}, F. and {Fabricius}, C. and {Fouesneau}, M. and {Fr{\'e}mat}, Y. and {Galluccio}, L. and {Guerrier}, A. and {Heiter}, U. and {Masana}, E. and {Messineo}, R. and {Mowlavi}, N. and {Nicolas}, C. and {Nienartowicz}, K. and {Pailler}, F. and {Panuzzo}, P. and {Riclet}, F. and {Roux}, W. and {Seabroke}, G.~M. and {Sordo{\o}rcit}, R. and {Th{\'e}venin}, F. and {Gracia-Abril}, G. and {Portell}, J. and {Teyssier}, D. and {Altmann}, M. and {Andrae}, R. and {Audard}, M. and {Bellas-Velidis}, I. and {Benson}, K. and {Berthier}, J. and {Blomme}, R. and {Burgess}, P.~W. and {Busonero}, D. and {Busso}, G. and {C{\'a}novas}, H. and {Carry}, B. and {Cellino}, A. and {Cheek}, N. and {Clementini}, G. and {Damerdji}, Y. and {Davidson}, M. and {de Teodoro}, P. and {Nu{\~n}ez Campos}, M. and {Delchambre}, L. and {Dell'Oro}, A. and {Esquej}, P. and {Fern{\'a}ndez-Hern{\'a}ndez}, J. and {Fraile}, E. and {Garabato}, D. and {Garc{\'\i}a-Lario}, P. and {Gosset}, E. and {Haigron}, R. and {Halbwachs}, J. -L. and {Hambly}, N.~C. and {Harrison}, D.~L. and {Hern{\'a}ndez}, J. and {Hestroffer}, D. and {Hodgkin}, S.~T. and {Holl}, B. and {Jan{\ss}en}, K. and {Jevardat de Fombelle}, G. and {Jordan}, S. and {Krone-Martins}, A. and {Lanzafame}, A.~C. and {L{\"o}ffler}, W. and {Marchal}, O. and {Marrese}, P.~M. and {Moitinho}, A. and {Muinonen}, K. and {Osborne}, P. and {Pancino}, E. and {Pauwels}, T. and {Recio-Blanco}, A. and {Reyl{\'e}}, C. and {Riello}, M. and {Rimoldini}, L. and {Roegiers}, T. and {Rybizki}, J. and {Sarro}, L.~M. and {Siopis}, C. and {Smith}, M. and {Sozzetti}, A. and {Utrilla}, E. and {van Leeuwen}, M. and {Abbas}, U. and {{\'A}brah{\'a}m}, P. and {Abreu Aramburu}, A. and {Aerts}, C. and {Aguado}, J.~J. and {Ajaj}, M. and {Aldea-Montero}, F. and {Altavilla}, G. and {{\'A}lvarez}, M.~A. and {Alves}, J. and {Anders}, F. and {Anderson}, R.~I. and {Anglada Varela}, E. and {Antoja}, T. and {Baines}, D. and {Baker}, S.~G. and {Balaguer-N{\'u}{\~n}ez}, L. and {Balbinot}, E. and {Balog}, Z. and {Barache}, C. and {Barbato}, D. and {Barros}, M. and {Barstow}, M.~A. and {Bartolom{\'e}}, S. and {Bassilana}, J. -L. and {Bauchet}, N. and {Becciani}, U. and {Bellazzini}, M. and {Berihuete}, A. and {Bernet}, M. and {Bertone}, S. and {Bianchi}, L. and {Binnenfeld}, A. and {Blanco-Cuaresma}, S. and {Blazere}, A. and {Boch}, T. and {Bombrun}, A. and {Bossini}, D. and {Bouquillon}, S. and {Bragaglia}, A. and {Bramante}, L. and {Breedt}, E. and {Bressan}, A. and {Brouillet}, N. and {Brugaletta}, E. and {Bucciarelli}, B. and {Burlacu}, A. and {Butkevich}, A.~G. and {Buzzi}, R. and {Caffau}, E. and {Cancelliere}, R. and {Cantat-Gaudin}, T. and {Carballo}, R. and {Carlucci}, T. and {Carnerero}, M.~I. and {Carrasco}, J.~M. and {Casamiquela}, L. and {Castellani}, M. and {Castro-Ginard}, A. and {Chaoul}, L. and {Charlot}, P. and {Chemin}, L. and {Chiaramida}, V. and {Chiavassa}, A. and {Chornay}, N. and {Comoretto}, G. and {Contursi}, G. and {Cooper}, W.~J. and {Cornez}, T. and {Cowell}, S. and {Crifo}, F. and {Cropper}, M. and {Crosta}, M. and {Crowley}, C. and {Dafonte}, C. and {Dapergolas}, A. and {David}, M. and {David}, P. and {de Laverny}, P. and {De Luise}, F. and {De March}, R. and {De Ridder}, J. and {de Souza}, R. and {de Torres}, A. and {del Peloso}, E.~F. and {del Pozo}, E. and {Delbo}, M. and {Delgado}, A. and {Delisle}, J. -B. and {Demouchy}, C. and {Dharmawardena}, T.~E. and {Di Matteo}, P. and {Diakite}, S. and {Diener}, C. and {Distefano}, E. and {Dolding}, C. and {Edvardsson}, B. and {Enke}, H. and {Fabre}, C. and {Fabrizio}, M. and {Faigler}, S. and {Fedorets}, G. and {Fernique}, P. and {Fienga}, A. and {Figueras}, F. and {Fournier}, Y. and {Fouron}, C. and {Fragkoudi}, F. and {Gai}, M. and {Garcia-Gutierrez}, A. and {Garcia-Reinaldos}, M. and {Garc{\'\i}a-Torres}, M. and {Garofalo}, A. and {Gavel}, A. and {Gavras}, P. and {Gerlach}, E. and {Geyer}, R. and {Giacobbe}, P. and {Gilmore}, G. and {Girona}, S. and {Giuffrida}, G. and {Gomel}, R. and {Gomez}, A. and {Gonz{\'a}lez-N{\'u}{\~n}ez}, J. and {Gonz{\'a}lez-Santamar{\'\i}a}, I. and {Gonz{\'a}lez-Vidal}, J.~J. and {Granvik}, M. and {Guillout}, P. and {Guiraud}, J. and {Guti{\'e}rrez-S{\'a}nchez}, R. and {Guy}, L.~P. and {Hatzidimitriou}, D. and {Hauser}, M. and {Haywood}, M. and {Helmer}, A. and {Helmi}, A. and {Sarmiento}, M.~H. and {Hidalgo}, S.~L. and {Hilger}, T. and {H{\l}adczuk}, N. and {Hobbs}, D. and {Holland}, G. and {Huckle}, H.~E. and {Jardine}, K. and {Jasniewicz}, G. and {Jean-Antoine Piccolo}, A. and {Jim{\'e}nez-Arranz}, {\'O}. and {Jorissen}, A. and {Juaristi Campillo}, J. and {Julbe}, F. and {Karbevska}, L. and {Kervella}, P. and {Khanna}, S. and {Kontizas}, M. and {Kordopatis}, G. and {Korn}, A.~J. and {K{\'o}sp{\'a}l}, {\'A} and {Kostrzewa-Rutkowska}, Z. and {Kruszy{\'n}ska}, K. and {Kun}, M. and {Laizeau}, P. and {Lambert}, S. and {Lanza}, A.~F. and {Lasne}, Y. and {Le Campion}, J. -F. and {Lebreton}, Y. and {Lebzelter}, T. and {Leccia}, S. and {Leclerc}, N. and {Lecoeur-Taibi}, I. and {Liao}, S. and {Licata}, E.~L. and {Lindstr{\o}m}, H.~E.~P. and {Lister}, T.~A. and {Livanou}, E. and {Lobel}, A. and {Lorca}, A. and {Loup}, C. and {Madrero Pardo}, P. and {Magdaleno Romeo}, A. and {Managau}, S. and {Mann}, R.~G. and {Manteiga}, M. and {Marchant}, J.~M. and {Marconi}, M. and {Marcos}, J. and {Marcos Santos}, M.~M.~S. and {Mar{\'\i}n Pina}, D. and {Marinoni}, S. and {Marocco}, F. and {Marshall}, D.~J. and {Polo}, L. Martin and {Mart{\'\i}n-Fleitas}, J.~M. and {Marton}, G. and {Mary}, N. and {Masip}, A. and {Massari}, D. and {Mastrobuono-Battisti}, A. and {Mazeh}, T. and {McMillan}, P.~J. and {Messina}, S. and {Michalik}, D. and {Millar}, N.~R. and {Mints}, A. and {Molina}, D. and {Molinaro}, R. and {Moln{\'a}r}, L. and {Monari}, G. and {Mongui{\'o}}, M. and {Montegriffo}, P. and {Montero}, A. and {Mor}, R. and {Mora}, A. and {Morbidelli}, R. and {Morel}, T. and {Morris}, D. and {Muraveva}, T. and {Murphy}, C.~P. and {Musella}, I. and {Nagy}, Z. and {Noval}, L. and {Oca{\~n}a}, F. and {Ogden}, A. and {Ordenovic}, C. and {Osinde}, J.~O. and {Pagani}, C. and {Pagano}, I. and {Palaversa}, L. and {Palicio}, P.~A. and {Pallas-Quintela}, L. and {Panahi}, A. and {Payne-Wardenaar}, S. and {Pe{\~n}alosa Esteller}, X. and {Penttil{\"a}}, A. and {Pichon}, B. and {Piersimoni}, A.~M. and {Pineau}, F. -X. and {Plachy}, E. and {Plum}, G. and {Poggio}, E. and {Pr{\v{s}}a}, A. and {Pulone}, L. and {Racero}, E. and {Ragaini}, S. and {Rainer}, M. and {Raiteri}, C.~M. and {Rambaux}, N. and {Ramos}, P. and {Ramos-Lerate}, M. and {Re Fiorentin}, P. and {Regibo}, S. and {Richards}, P.~J. and {Rios Diaz}, C. and {Ripepi}, V. and {Riva}, A. and {Rix}, H. -W. and {Rixon}, G. and {Robichon}, N. and {Robin}, A.~C. and {Robin}, C. and {Roelens}, M. and {Rogues}, H.~R.~O. and {Rohrbasser}, L. and {Romero-G{\'o}mez}, M. and {Rowell}, N. and {Royer}, F. and {Ruz Mieres}, D. and {Rybicki}, K.~A. and {Sadowski}, G. and {S{\'a}ez N{\'u}{\~n}ez}, A. and {Sagrist{\`a} Sell{\'e}s}, A. and {Sahlmann}, J. and {Salguero}, E. and {Samaras}, N. and {Sanchez Gimenez}, V. and {Sanna}, N. and {Santove{\~n}a}, R. and {Sarasso}, M. and {Schultheis}, M. and {Sciacca}, E. and {Segol}, M. and {Segovia}, J.~C. and {S{\'e}gransan}, D. and {Semeux}, D. and {Shahaf}, S. and {Siddiqui}, H.~I. and {Siebert}, A. and {Siltala}, L. and {Silvelo}, A. and {Slezak}, E. and {Slezak}, I. and {Smart}, R.~L. and {Snaith}, O.~N. and {Solano}, E. and {Solitro}, F. and {Souami}, D. and {Souchay}, J. and {Spagna}, A. and {Spina}, L. and {Spoto}, F. and {Steele}, I.~A. and {Steidelm{\"u}ller}, H. and {Stephenson}, C.~A. and {S{\"u}veges}, M. and {Surdej}, J. and {Szabados}, L. and {Szegedi-Elek}, E. and {Taris}, F. and {Taylo}, M.~B. and {Teixeira}, R. and {Tolomei}, L. and {Tonello}, N. and {Torra}, F. and {Torra}, J. and {Torralba Elipe}, G. and {Trabucchi}, M. and {Tsounis}, A.~T. and {Turon}, C. and {Ulla}, A. and {Unger}, N. and {Vaillant}, M.~V. and {van Dillen}, E. and {van Reeven}, W. and {Vanel}, O. and {Vecchiato}, A. and {Viala}, Y. and {Vicente}, D. and {Voutsinas}, S. and {Weiler}, M. and {Wevers}, T. and {Wyrzykowski}, L. and {Yoldas}, A. and {Yvard}, P. and {Zhao}, H. and {Zorec}, J. and {Zucker}, S. and {Zwitter}, T.},
        title = "{Gaia Data Release 3: Summary of the content and survey properties}",
      journal = {arXiv e-prints},
         year = 2022,
        month = jul,
          eid = {arXiv:2208.00211},
        pages = {arXiv:2208.00211},
archivePrefix = {arXiv},
       eprint = {2208.00211},
 primaryClass = {astro-ph.GA},
       adsurl = {https://ui.adsabs.harvard.edu/abs/2022arXiv220800211G}
}

@ARTICLE{Schmidt2023,
       author = {{Schmidt}, Stephen P. and {Schlaufman}, Kevin C. and {Ding}, Keyi and {Grunblatt}, Samuel K. and {Carmichael}, Theron and {Bieryla}, Allyson and {Rodriguez}, Joseph E. and {Schulte}, Jack and {Vowell}, Noah and {Zhou}, George and {Quinn}, Samuel N. and {Yee}, Samuel W. and {Winn}, Joshua N. and {Hartman}, Joel D. and {Latham}, David W. and {Caldwell}, Douglas A. and {Fausnaugh}, M.~M. and {Hedges}, Christina and {Jenkins}, Jon M. and {Osborn}, Hugh P. and {Seager}, S.},
        title = "{Verification of Gaia Data Release 3 Single-lined Spectroscopic Binary Solutions With Three Transiting Low-mass Secondaries}",
      journal = {\aj},
         year = 2023,
        month = dec,
       volume = {166},
       number = {6},
          eid = {225},
        pages = {225},
          doi = {10.3847/1538-3881/ad0135},
archivePrefix = {arXiv},
       eprint = {2310.07936},
 primaryClass = {astro-ph.SR},
       adsurl = {https://ui.adsabs.harvard.edu/abs/2023AJ....166..225S}
}

@ARTICLE{benni2020,
       author = {{Benni}, P. and {Burdanov}, A. and {Sokov}, E. and {Barkaoui}, K. and {Team}, G.~F. and {Team}, S. and {Krushinsky}, V.},
        title = "{First Discovery of the Galactic Plane eXoplanet Survey: GPX-1b, a Transiting 15 MJup Companion to a Rapidly Rotating F-type Star (Abstract)}",
      journal = {Journal of the American Association of Variable Star Observers (JAAVSO)},
         year = 2020,
        month = jun,
       volume = {48},
       number = {1},
        pages = {104},
       adsurl = {https://ui.adsabs.harvard.edu/abs/2020JAVSO..48..104B}
}

@ARTICLE{grieves2021,
       author = {{Grieves}, Nolan and {Bouchy}, Fran{\c{c}}ois and {Lendl}, Monika and {Carmichael}, Theron and {Mireles}, Ismael and {Shporer}, Avi and {McLeod}, Kim K. and {Collins}, Karen A. and {Brahm}, Rafael and {Stassun}, Keivan G. and {Gill}, Sam and {Bouma}, Luke G. and {Guillot}, Tristan and {Cointepas}, Marion and {Dos Santos}, Leonardo A. and {Casewell}, Sarah L. and {Jenkins}, Jon M. and {Henning}, Thomas and {Nielsen}, Louise D. and {Psaridi}, Angelica and {Udry}, St{\'e}phane and {S{\'e}gransan}, Damien and {Eastman}, Jason D. and {Zhou}, George and {Abe}, Lyu and {Agabi}, Abelkrim and {Bakos}, Gaspar and {Charbonneau}, David and {Collins}, Kevin I. and {Colon}, Knicole D. and {Crouzet}, Nicolas and {Dransfield}, Georgina and {Evans}, Phil and {Goeke}, Robert F. and {Hart}, Rhodes and {Irwin}, Jonathan M. and {Jensen}, Eric L.~N. and {Jord{\'a}n}, Andr{\'e}s and {Kielkopf}, John F. and {Latham}, David W. and {Marie-Sainte}, Wenceslas and {M{\'e}karnia}, Djamel and {Nelson}, Peter and {Quinn}, Samuel N. and {Radford}, Don J. and {Rodriguez}, David R. and {Rowden}, Pamela and {Schmider}, Fran{\c{c}}ois-Xavier and {Schwarz}, Richard P. and {Smith}, Jeffrey C. and {Stockdale}, Chris and {Suarez}, Olga and {Tan}, Thiam-Guan and {Triaud}, Amaury H.~M.~J. and {Waalkes}, William and {Wingham}, Geof},
        title = "{Populating the brown dwarf and stellar boundary: Five stars with transiting companions near the hydrogen-burning mass limit}",
      journal = {\aap},
         year = 2021,
        month = aug,
       volume = {652},
          eid = {A127},
        pages = {A127},
          doi = {10.1051/0004-6361/202141145},
archivePrefix = {arXiv},
       eprint = {2107.03480},
 primaryClass = {astro-ph.SR},
       adsurl = {https://ui.adsabs.harvard.edu/abs/2021A&A...652A.127G}
}

@ARTICLE{subjak2024,
       author = {{\v{S}ubjak}, J{\'a}n and {Latham}, David W. and {Quinn}, Samuel N. and {Berlind}, Perry and {Calkins}, Michael L. and {Esquerdo}, Gilbert A. and {Brahm}, Rafael and {Caballero}, Jos{\'e} A. and {Collins}, Karen A. and {Guenther}, Eike and {Jan{\'\i}k}, Jan and {Kab{\'a}th}, Petr and {Schwarz}, Richard P. and {Tan}, Thiam-Guan and {Vanzi}, Leonardo and {Zambelli}, Roberto and {Ziegler}, Carl and {Jenkins}, Jon M. and {Mireles}, Ismael and {Seager}, Sara and {Shporer}, Avi and {Striegel}, Stephanie and {Winn}, Joshua N.},
        title = "{Evolution of BD-14 3065b (TOI-4987b) from giant planet to brown dwarf as possible evidence of deuterium burning at old stellar ages}",
      journal = {\aap},
         year = 2024,
        month = aug,
       volume = {688},
          eid = {A120},
        pages = {A120},
          doi = {10.1051/0004-6361/202349028},
archivePrefix = {arXiv},
       eprint = {2403.12311},
 primaryClass = {astro-ph.EP},
       adsurl = {https://ui.adsabs.harvard.edu/abs/2024A&A...688A.120S}
}

@ARTICLE{irradiationmodels,
       author = {{Mukherjee}, Sagnick and {Fortney}, Jonathan J. and {Carmichael}, Theron W. and {Davis}, C. Evan and {Thorngren}, Daniel P.},
        title = "{The Impact of Irradiation on the Radius and Thermal Evolution of Transiting Brown Dwarfs}",
      journal = {\apj},
         year = 2026,
        month = apr,
       volume = {1000},
       number = {2},
          eid = {309},
        pages = {309},
          doi = {10.3847/1538-4357/ae3539},
archivePrefix = {arXiv},
       eprint = {2512.08249},
 primaryClass = {astro-ph.EP},
       adsurl = {https://ui.adsabs.harvard.edu/abs/2026ApJ..1000..309M}
}

@ARTICLE{Henderson2024b,
       author = {{Henderson}, Beth A. and {Casewell}, Sarah L. and {Jord{\'a}n}, Andr{\'e}s and {Brahm}, Rafael and {Henning}, Thomas and {Gill}, Samuel and {Mayorga}, L.~C. and {Ziegler}, Carl and {Stassun}, Keivan G. and {Goad}, Michael R. and {Acton}, Jack and {Alves}, Douglas R. and {Anderson}, David R. and {Apergis}, Ioannis and {Armstrong}, David J. and {Bayliss}, Daniel and {Burleigh}, Matthew R. and {Dragomir}, Diana and {Gillen}, Edward and {G{\"u}nther}, Maximilian N. and {Hedges}, Christina and {Hesse}, Katharine M. and {Hobson}, Melissa J. and {Jenkins}, James S. and {Jenkins}, Jon M. and {Kendall}, Alicia and {Lendl}, Monika and {Lund}, Michael B. and {McCormac}, James and {Moyano}, Maximiliano and {Osborn}, Ares and {Pinto}, Marcelo Tala and {Ramsay}, Gavin and {Rapetti}, David and {Saha}, Suman and {Seager}, Sara and {Trifonov}, Trifon and {Udry}, St{\'e}phane and {Vines}, Jose I. and {West}, Richard G. and {Wheatley}, Peter J. and {Winn}, Joshua N. and {Zivave}, Tafadzwa},
        title = "{TOI-2490b - the most eccentric brown dwarf transiting in the brown dwarf desert}",
      journal = {\mnras},
         year = 2024,
        month = sep,
       volume = {533},
       number = {3},
        pages = {2823-2842},
          doi = {10.1093/mnras/stae1940},
archivePrefix = {arXiv},
       eprint = {2408.04475},
 primaryClass = {astro-ph.EP},
       adsurl = {https://ui.adsabs.harvard.edu/abs/2024MNRAS.533.2823H}
}

@ARTICLE{Barkaoui2025,
       author = {{Barkaoui}, K. and {Sebastian}, D. and {Z{\'u}{\~n}iga-Fern{\'a}ndez}, S. and {Triaud}, A.~H.~M.~J. and {Rackham}, B.~V. and {Burgasser}, A.~J. and {Carmichael}, T.~W. and {Gillon}, M. and {Theissen}, C. and {Softich}, E. and {Rojas-Ayala}, B. and {Srdoc}, G. and {Soubkiou}, A. and {Fukui}, A. and {Timmermans}, M. and {Stalport}, M. and {Burdanov}, A. and {Ciardi}, D.~R. and {Collins}, K.~A. and {Davis}, Y.~T. and {Davoudi}, F. and {de Wit}, J. and {Demory}, B.~O. and {Deveny}, S. and {Dransfield}, G. and {Ducrot}, E. and {Florian}, L. and {Gan}, T. and {G{\'o}mez Maqueo Chew}, Y. and {Hooton}, M.~J. and {Howell}, S.~B. and {Jenkins}, J.~M. and {Littlefield}, C. and {Mart{\'\i}n}, E.~L. and {Murgas}, F. and {Niraula}, P. and {Palle}, E. and {Pedersen}, P.~P. and {Pozuelos}, F.~J. and {Queloz}, D. and {Ricker}, G. and {Schwarz}, R.~P. and {Seager}, S. and {Shporer}, A. and {Scott}, M.~G. and {Stockdale}, C. and {Winn}, J.},
        title = "{TOI-6508 b: A massive transiting brown dwarf orbiting a low-mass star}",
      journal = {\aap},
         year = 2025,
        month = apr,
       volume = {696},
          eid = {A44},
        pages = {A44},
          doi = {10.1051/0004-6361/202453508},
archivePrefix = {arXiv},
       eprint = {2502.19940},
 primaryClass = {astro-ph.EP},
       adsurl = {https://ui.adsabs.harvard.edu/abs/2025A&A...696A..44B}
}

@ARTICLE{Chabrier2023,
       author = {{Chabrier}, Gilles and {Baraffe}, Isabelle and {Phillips}, Mark and {Debras}, Florian},
        title = "{Impact of a new H/He equation of state on the evolution of massive brown dwarfs. New determination of the hydrogen burning limit}",
      journal = {\aap},
         year = 2023,
        month = mar,
       volume = {671},
          eid = {A119},
        pages = {A119},
          doi = {10.1051/0004-6361/202243832},
archivePrefix = {arXiv},
       eprint = {2212.07153},
 primaryClass = {astro-ph.SR},
       adsurl = {https://ui.adsabs.harvard.edu/abs/2023A&A...671A.119C}
}

@ARTICLE{KratterLodato2016,
       author = {{Kratter}, Kaitlin and {Lodato}, Giuseppe},
        title = "{Gravitational Instabilities in Circumstellar Disks}",
      journal = {\araa},
         year = 2016,
        month = sep,
       volume = {54},
        pages = {271-311},
          doi = {10.1146/annurev-astro-081915-023307},
archivePrefix = {arXiv},
       eprint = {1603.01280},
 primaryClass = {astro-ph.SR},
       adsurl = {https://ui.adsabs.harvard.edu/abs/2016ARA&A..54..271K}
}

@ARTICLE{mist1,
   author = {{Dotter}, A.},
    title = "{MESA Isochrones and Stellar Tracks (MIST) 0: Methods for the Construction of Stellar Isochrones}",
  journal = {\apjs},
archivePrefix = "arXiv",
   eprint = {1601.05144},
 primaryClass = "astro-ph.SR",
     year = 2016,
    month = jan,
   volume = 222,
      eid = {8},
    pages = {8},
      doi = {10.3847/0067-0049/222/1/8},
   adsurl = {http://adsabs.harvard.edu/abs/2016ApJS..222....8D}
}

@ARTICLE{mist2,
   author = {{Choi}, J. and {Dotter}, A. and {Conroy}, C. and {Cantiello}, M. and 
	{Paxton}, B. and {Johnson}, B.~D.},
    title = "{Mesa Isochrones and Stellar Tracks (MIST). I. Solar-scaled Models}",
  journal = {\apj},
archivePrefix = "arXiv",
   eprint = {1604.08592},
 primaryClass = "astro-ph.SR",
     year = 2016,
    month = jun,
   volume = 823,
      eid = {102},
    pages = {102},
      doi = {10.3847/0004-637X/823/2/102},
   adsurl = {http://adsabs.harvard.edu/abs/2016ApJ...823..102C}
}

@ARTICLE{mist3,
   author = {{Paxton}, B. and {Marchant}, P. and {Schwab}, J. and {Bauer}, E.~B. and 
	{Bildsten}, L. and {Cantiello}, M. and {Dessart}, L. and {Farmer}, R. and 
	{Hu}, H. and {Langer}, N. and {Townsend}, R.~H.~D. and {Townsley}, D.~M. and 
	{Timmes}, F.~X.},
    title = "{Modules for Experiments in Stellar Astrophysics (MESA): Binaries, Pulsations, and Explosions}",
  journal = {\apjs},
archivePrefix = "arXiv",
   eprint = {1506.03146},
 primaryClass = "astro-ph.SR",
     year = 2015,
    month = sep,
   volume = 220,
      eid = {15},
    pages = {15},
      doi = {10.1088/0067-0049/220/1/15},
   adsurl = {http://adsabs.harvard.edu/abs/2015ApJS..220...15P}
}

@ARTICLE{Beatty2018,
       author = {{Beatty}, Thomas G. and {Morley}, Caroline V. and {Curtis}, Jason L. and {Burrows}, Adam and {Davenport}, James R.~A. and {Montet}, Benjamin T.},
        title = "{A Significant Overluminosity in the Transiting Brown Dwarf CWW 89Ab}",
      journal = {\aj},
         year = 2018,
        month = oct,
       volume = {156},
       number = {4},
          eid = {168},
        pages = {168},
          doi = {10.3847/1538-3881/aad697},
archivePrefix = {arXiv},
       eprint = {1807.11500},
 primaryClass = {astro-ph.SR},
       adsurl = {https://ui.adsabs.harvard.edu/abs/2018AJ....156..168B}
}

@ARTICLE{Giacalone2026,
       author = {{Giacalone}, Steven and {Howard}, Andrew W. and {Gilbert}, Gregory J. and {Van Zandt}, Judah and {Petigura}, Erik A. and {Handley}, Luke B.},
        title = "{The Transition from Giant Planets to Brown Dwarfs Beyond 1 au from the Stellar Metallicity Distribution}",
      journal = {\aj},
         year = 2026,
        month = feb,
       volume = {171},
       number = {2},
          eid = {75},
        pages = {75},
          doi = {10.3847/1538-3881/ae2911},
archivePrefix = {arXiv},
       eprint = {2511.11818},
 primaryClass = {astro-ph.EP},
       adsurl = {https://ui.adsabs.harvard.edu/abs/2026AJ....171...75G}
}

@ARTICLE{Beatty2026,
       author = {{Beatty}, Thomas G.},
        title = "{A Systematic Trend in the Observed vs. Predicted Radii of Transiting Brown Dwarfs}",
      journal = {arXiv e-prints},
         year = 2026,
        month = jul,
          eid = {arXiv:2607.27352},
        pages = {arXiv:2607.27352},
          doi = {10.48550/arXiv.2607.27352},
archivePrefix = {arXiv},
       eprint = {2607.27352},
 primaryClass = {astro-ph.EP},
       adsurl = {https://ui.adsabs.harvard.edu/abs/2026arXiv260727352B}
}

@ARTICLE{Carmichael2021,
       author = {{Carmichael}, Theron W.},
        title = "{Improved radius determinations for the transiting brown dwarf population in the era of Gaia and TESS}",
      journal = {\mnras},
         year = 2023,
        month = mar,
       volume = {519},
       number = {4},
        pages = {5177-5190},
          doi = {10.1093/mnras/stac3720},
archivePrefix = {arXiv},
       eprint = {2212.02502},
 primaryClass = {astro-ph.SR},
       adsurl = {https://ui.adsabs.harvard.edu/abs/2023MNRAS.519.5177C}
}

@ARTICLE{Lindegren2018,
   author = {{Lindegren}, L. and {Hern{\'a}ndez}, J. and {Bombrun}, A. and 
	{Klioner}, S. and {Bastian}, U. and {Ramos-Lerate}, M. and {de Torres}, A. and 
	{Steidelm{\"u}ller}, H. and {Stephenson}, C. and {Hobbs}, D. and 
	{Lammers}, U. and {Biermann}, M. and {Geyer}, R. and {Hilger}, T. and 
	{Michalik}, D. and {Stampa}, U. and {McMillan}, P.~J. and {Casta{\~n}eda}, J. and 
	{Clotet}, M. and {Comoretto}, G. and {Davidson}, M. and {Fabricius}, C. and 
	{Gracia}, G. and {Hambly}, N.~C. and {Hutton}, A. and {Mora}, A. and 
	{Portell}, J. and {van Leeuwen}, F. and {Abbas}, U. and {Abreu}, A. and 
	{Altmann}, M. and {Andrei}, A. and {Anglada}, E. and {Balaguer-N{\'u}{\~n}ez}, L. and 
	{Barache}, C. and {Becciani}, U. and {Bertone}, S. and {Bianchi}, L. and 
	{Bouquillon}, S. and {Bourda}, G. and {Br{\"u}semeister}, T. and 
	{Bucciarelli}, B. and {Busonero}, D. and {Buzzi}, R. and {Cancelliere}, R. and 
	{Carlucci}, T. and {Charlot}, P. and {Cheek}, N. and {Crosta}, M. and 
	{Crowley}, C. and {de Bruijne}, J. and {de Felice}, F. and {Drimmel}, R. and 
	{Esquej}, P. and {Fienga}, A. and {Fraile}, E. and {Gai}, M. and 
	{Garralda}, N. and {Gonz{\'a}lez-Vidal}, J.~J. and {Guerra}, R. and 
	{Hauser}, M. and {Hofmann}, W. and {Holl}, B. and {Jordan}, S. and 
	{Lattanzi}, M.~G. and {Lenhardt}, H. and {Liao}, S. and {Licata}, E. and 
	{Lister}, T. and {L{\"o}ffler}, W. and {Marchant}, J. and {Martin-Fleitas}, J.-M. and 
	{Messineo}, R. and {Mignard}, F. and {Morbidelli}, R. and {Poggio}, E. and 
	{Riva}, A. and {Rowell}, N. and {Salguero}, E. and {Sarasso}, M. and 
	{Sciacca}, E. and {Siddiqui}, H. and {Smart}, R.~L. and {Spagna}, A. and 
	{Steele}, I. and {Taris}, F. and {Torra}, J. and {van Elteren}, A. and 
	{van Reeven}, W. and {Vecchiato}, A.},
    title = "{Gaia Data Release 2. The astrometric solution}",
  journal = {\aap},
archivePrefix = "arXiv",
   eprint = {1804.09366},
 primaryClass = "astro-ph.IM",
     year = 2018,
    month = aug,
   volume = 616,
      eid = {A2},
    pages = {A2},
      doi = {10.1051/0004-6361/201832727},
   adsurl = {https://ui.adsabs.harvard.edu/abs/2018A%26A...616A...2L}
}

@article{Mann2019,
doi = {10.3847/1538-4357/aaf3bc},
url = {https://doi.org/10.3847/1538-4357/aaf3bc},
year = {2019},
month = {jan},
publisher = {The American Astronomical Society},
volume = {871},
number = {1},
pages = {63},
author = {Mann, Andrew W. and Dupuy, Trent and Kraus, Adam L. and Gaidos, Eric and Ansdell, Megan and Ireland, Michael and Rizzuto, Aaron C. and Hung, Chao-Ling and Dittmann, Jason and Factor, Samuel and Feiden, Gregory and Martinez, Raquel A. and Ruíz-Rodríguez, Dary and Chia Thao, Pa},
title = {How to Constrain Your M Dwarf. II. The Mass–Luminosity–Metallicity Relation from 0.075 to 0.70 Solar Masses},
journal = {The Astrophysical Journal}
}

@ARTICLE{linmix,
       author = {{Kelly}, Brandon C.},
        title = "{Some Aspects of Measurement Error in Linear Regression of Astronomical Data}",
      journal = {\apj},
         year = 2007,
        month = aug,
       volume = {665},
       number = {2},
        pages = {1489-1506},
          doi = {10.1086/519947},
archivePrefix = {arXiv},
       eprint = {0705.2774},
 primaryClass = {astro-ph},
       adsurl = {https://ui.adsabs.harvard.edu/abs/2007ApJ...665.1489K}
}

@ARTICLE{Salaris1993,
       author = {{Salaris}, Maurizio and {Chieffi}, Alessandro and {Straniero}, Oscar},
        title = "{The alpha -enhanced Isochrones and Their Impact on the FITS to the Galactic Globular Cluster System}",
      journal = {\apj},
         year = 1993,
        month = sep,
       volume = {414},
        pages = {580},
          doi = {10.1086/173105},
       adsurl = {https://ui.adsabs.harvard.edu/abs/1993ApJ...414..580S}
}

@ARTICLE{VandenBerg2000,
       author = {{VandenBerg}, Don A. and {Swenson}, Fritz J. and {Rogers}, Forrest J. and {Iglesias}, Carlos A. and {Alexander}, David R.},
        title = "{Models for Old, Metal-poor Stars with Enhanced {\ensuremath{\alpha}}-Element Abundances. I. Evolutionary Tracks and ZAHB Loci; Observational Constraints}",
      journal = {\apj},
         year = 2000,
        month = mar,
       volume = {532},
       number = {1},
        pages = {430-452},
          doi = {10.1086/308544},
       adsurl = {https://ui.adsabs.harvard.edu/abs/2000ApJ...532..430V}
}

@ARTICLE{Dotter2008,
       author = {{Dotter}, Aaron and {Chaboyer}, Brian and {Jevremovi{\'c}}, Darko and {Kostov}, Veselin and {Baron}, E. and {Ferguson}, Jason W.},
        title = "{The Dartmouth Stellar Evolution Database}",
      journal = {\apjs},
         year = 2008,
        month = sep,
       volume = {178},
       number = {1},
        pages = {89-101},
          doi = {10.1086/589654},
archivePrefix = {arXiv},
       eprint = {0804.4473},
 primaryClass = {astro-ph},
       adsurl = {https://ui.adsabs.harvard.edu/abs/2008ApJS..178...89D}
}

@ARTICLE{MaGe2014,
       author = {{Ma}, Bo and {Ge}, Jian},
        title = "{Statistical properties of brown dwarf companions: implications for different formation mechanisms}",
      journal = {\mnras},
         year = 2014,
        month = apr,
       volume = {439},
       number = {3},
        pages = {2781-2789},
          doi = {10.1093/mnras/stu134},
archivePrefix = {arXiv},
       eprint = {1303.6442},
 primaryClass = {astro-ph.EP},
       adsurl = {https://ui.adsabs.harvard.edu/abs/2014MNRAS.439.2781M}
}

@ARTICLE{Mehrotra2026,
       author = {{Mehrotra}, Aarushi and {Hsu}, Chih-Chun and {Wang}, Jason J. and {Theissen}, Christopher A. and {Burgasser}, Adam J.},
        title = "{Evidence of Radius Inflation Based on 50 Transiting Brown Dwarfs and Low-mass Stellar Companions}",
      journal = {Research Notes of the American Astronomical Society},
         year = 2026,
        month = may,
       volume = {10},
       number = {5},
          eid = {128},
        pages = {128},
          doi = {10.3847/2515-5172/ae7043},
archivePrefix = {arXiv},
       eprint = {2605.22655},
 primaryClass = {astro-ph.SR},
       adsurl = {https://ui.adsabs.harvard.edu/abs/2026RNAAS..10..128M}
}

@ARTICLE{Steinrueck2023,
       author = {{Steinrueck}, Maria E. and {Koskinen}, Tommi and {Lavvas}, Panayotis and {Parmentier}, Vivien and {Zieba}, Sebastian and {Tan}, Xianyu and {Zhang}, Xi and {Kreidberg}, Laura},
        title = "{Photochemical Hazes Dramatically Alter Temperature Structure and Atmospheric Circulation in 3D Simulations of Hot Jupiters}",
      journal = {\apj},
         year = 2023,
        month = jul,
       volume = {951},
       number = {2},
          eid = {117},
        pages = {117},
          doi = {10.3847/1538-4357/acd4bb},
archivePrefix = {arXiv},
       eprint = {2305.09654},
 primaryClass = {astro-ph.EP},
       adsurl = {https://ui.adsabs.harvard.edu/abs/2023ApJ...951..117S}
}

@ARTICLE{Ohno2020,
       author = {{Ohno}, Kazumasa and {Kawashima}, Yui},
        title = "{Super-Rayleigh Slopes in Transmission Spectra of Exoplanets Generated by Photochemical Haze}",
      journal = {\apjl},
         year = 2020,
        month = jun,
       volume = {895},
       number = {2},
          eid = {L47},
        pages = {L47},
          doi = {10.3847/2041-8213/ab93d7},
archivePrefix = {arXiv},
       eprint = {2005.08880},
 primaryClass = {astro-ph.EP},
       adsurl = {https://ui.adsabs.harvard.edu/abs/2020ApJ...895L..47O}
}

@ARTICLE{TidalHeating2,
       author = {{Fuller}, Jim and {Guillot}, Tristan and {Mathis}, Stephane and {Murray}, Carl},
        title = "{Tidal Dissipation in Giant Planets}",
      journal = {\ssr},
         year = 2024,
        month = feb,
       volume = {220},
       number = {2},
          eid = {22},
        pages = {22},
          doi = {10.1007/s11214-024-01055-4},
archivePrefix = {arXiv},
       eprint = {2402.05338},
 primaryClass = {astro-ph.EP},
       adsurl = {https://ui.adsabs.harvard.edu/abs/2024SSRv..220...22F}
}

@ARTICLE{OGTidalHeating2001,
       author = {{Bodenheimer}, Peter and {Lin}, D.~N.~C. and {Mardling}, R.~A.},
        title = "{On the Tidal Inflation of Short-Period Extrasolar Planets}",
      journal = {\apj},
         year = 2001,
        month = feb,
       volume = {548},
       number = {1},
        pages = {466-472},
          doi = {10.1086/318667},
       adsurl = {https://ui.adsabs.harvard.edu/abs/2001ApJ...548..466B}
}

@ARTICLE{Teske2024,
       author = {{Teske}, Johanna K.},
        title = "{The Star─Planet Composition Connection}",
      journal = {\araa},
         year = 2024,
        month = sep,
       volume = {62},
       number = {1},
        pages = {333-368},
          doi = {10.1146/annurev-astro-071221-053007},
       adsurl = {https://ui.adsabs.harvard.edu/abs/2024ARA&A..62..333T}
}

@ARTICLE{Curtis2019,
       author = {{Curtis}, Jason Lee and {Ag{\"u}eros}, Marcel A. and {Douglas}, Stephanie T. and {Meibom}, S{\o}ren},
        title = "{A Temporary Epoch of Stalled Spin-down for Low-mass Stars: Insights from NGC 6811 with Gaia and Kepler}",
      journal = {\apj},
         year = 2019,
        month = jul,
       volume = {879},
       number = {1},
          eid = {49},
        pages = {49},
          doi = {10.3847/1538-4357/ab2393},
archivePrefix = {arXiv},
       eprint = {1905.06869},
 primaryClass = {astro-ph.SR},
       adsurl = {https://ui.adsabs.harvard.edu/abs/2019ApJ...879...49C}
}

@ARTICLE{Jackson2018,
       author = {{Jackson}, R.~J. and {Deliyannis}, Constantine P. and {Jeffries}, R.~D.},
        title = "{The inflated radii of M dwarfs in the Pleiades}",
      journal = {\mnras},
         year = 2018,
        month = may,
       volume = {476},
       number = {3},
        pages = {3245-3262},
          doi = {10.1093/mnras/sty374},
archivePrefix = {arXiv},
       eprint = {1802.04288},
 primaryClass = {astro-ph.SR},
       adsurl = {https://ui.adsabs.harvard.edu/abs/2018MNRAS.476.3245J}
}

@ARTICLE{Mann2014,
       author = {{Mann}, Andrew W. and {Deacon}, Niall R. and {Gaidos}, Eric and {Ansdell}, Megan and {Brewer}, John M. and {Liu}, Michael C. and {Magnier}, Eugene A. and {Aller}, Kimberly M.},
        title = "{Prospecting in Ultracool Dwarfs: Measuring the Metallicities of Mid- and Late-M Dwarfs}",
      journal = {\aj},
         year = 2014,
        month = jun,
       volume = {147},
       number = {6},
          eid = {160},
        pages = {160},
          doi = {10.1088/0004-6256/147/6/160},
archivePrefix = {arXiv},
       eprint = {1403.5560},
 primaryClass = {astro-ph.SR},
       adsurl = {https://ui.adsabs.harvard.edu/abs/2014AJ....147..160M}
}

@ARTICLE{Ferreira2026,
       author = {{Ferreira}, Thiago and {Rice}, Malena},
        title = "{On the Eccentricity Distribution and Tidal Evolution of Transiting Brown Dwarfs}",
      journal = {\aj},
         year = 2026,
        month = aug,
       volume = {172},
       number = {2},
          eid = {111},
        pages = {111},
          doi = {10.3847/1538-3881/ae8541},
archivePrefix = {arXiv},
       eprint = {2607.02682},
 primaryClass = {astro-ph.EP},
       adsurl = {https://ui.adsabs.harvard.edu/abs/2026AJ....172..111F}
}

@ARTICLE{Mireles2026,
       author = {{Mireles}, Ismael and {Ulmer-Moll}, Sol{\`e}ne and {Liveoak}, Donald and {Dragomir}, Diana and {Korth}, Judith and {Venner}, Alexander and {Collins}, Karen A. and {Triaud}, Amaury H.~M.~J. and {Guillot}, Tristan and {Petit}, Antoine and {Carmichael}, Theron and {Millholland}, Sarah and {Hallatt}, Tim and {Parviainen}, Hannu and {Osborn}, Hugh P. and {Rapetti}, David and {Baycroft}, Thomas A. and {Bhatnagar}, Siddharth and {Bouchy}, Fran{\c{c}}ois and {Dancikova}, Radmila and {Figueira}, Pedro and {Lendl}, Monika and {Udry}, St{\'e}phane and {Wheatley}, Peter and {Abe}, Lyu and {Agabi}, Abdelkrim and {Beltrame}, Matteo and {Bendjoya}, Philippe and {Deloupy}, Vincent and {M{\'e}karnia}, Djamel and {Schmider}, Fran{\c{c}}ois-Xavier and {Su{\'a}rez}, Olga and {Barkaoui}, Khalid and {Horne}, Keith and {Murgas}, Felipe and {Palle}, Enric and {Schwarz}, Richard P. and {Sefako}, Ramotholo and {Shporer}, Avi and {Srdoc}, Gregor and {Stockdale}, Chris and {Wilkin}, Francis P. and {Hartman}, Joel D. and {Sgro}, Lauren A. and {Tan}, Thiam-Guan and {Jenkins}, Jon M. and {B{\'o}di}, Attila and {Havell}, David and {Rivett}, Darren and {Transom}, Ian},
        title = "{Uncovering the rapidly evolving orbits of the dynamic TOI-201 system}",
      journal = {Science Advances},
         year = 2026,
        month = apr,
       volume = {12},
        pages = {6.2618},
          doi = {10.1126/sciadv.aef2618},
archivePrefix = {arXiv},
       eprint = {2604.23929},
 primaryClass = {astro-ph.EP},
       adsurl = {https://ui.adsabs.harvard.edu/abs/2026SciA...12f2618M}
}

@ARTICLE{Zhang2026,
       author = {{Zhang}, Elina Yuchen and {Carmichael}, Theron W. and {Huber}, Daniel and {Stassun}, Keivan G. and {Fukui}, Akihiko and {Narita}, Norio and {Murgas}, Felipe and {Palle}, Enric and {Latham}, David W. and {Calkins}, Michael L. and {Seager}, Sara and {Winn}, Joshua N. and {Vezie}, Michael and {Hounsell}, Rebekah and {Osborn}, Hugh P. and {Caldwell}, Douglas A. and {Jenkins}, Jon M.},
        title = "{An Oasis in the Brown Dwarf Desert: Confirmation of Two Low-mass Transiting Brown Dwarfs Discovered by TESS}",
      journal = {\aj},
         year = 2026,
        month = feb,
       volume = {171},
       number = {2},
          eid = {62},
        pages = {62},
          doi = {10.3847/1538-3881/ae23c7},
archivePrefix = {arXiv},
       eprint = {2503.05115},
 primaryClass = {astro-ph.SR},
       adsurl = {https://ui.adsabs.harvard.edu/abs/2026AJ....171...62Z}
}

@ARTICLE{Henderson2024a,
       author = {{Henderson}, Beth A. and {Casewell}, Sarah L. and {Goad}, Michael R. and {Acton}, Jack S. and {G{\"u}nther}, Maximilian N. and {Nielsen}, Louise D. and {Burleigh}, Matthew R. and {Belardi}, Claudia and {Tilbrook}, Rosanna H. and {Turner}, Oliver and {Howell}, Steve B. and {Clark}, Catherine A. and {Littlefield}, Colin and {Barkaoui}, Khalid and {Alves}, Douglas R. and {Anderson}, David R. and {Bayliss}, Daniel and {Bouchy}, Francois and {Bryant}, Edward M. and {Dransfield}, George and {Ducrot}, Elsa and {Eigm{\"u}ller}, Philipp and {Gill}, Samuel and {Gillen}, Edward and {Gillon}, Micha{\"e}l and {Hawthorn}, Faith and {Hooton}, Matthew J. and {Jackman}, James A.~G. and {Jehin}, Emmanuel and {Jenkins}, James S. and {Kendall}, Alicia and {Lendl}, Monika and {McCormac}, James and {Moyano}, Maximiliano and {Pedersen}, Peter Pihlmann and {Pozuelos}, Francisco J. and {Ramsay}, Gavin and {Sefako}, Ramotholo R. and {Timmermans}, Mathilde and {Triaud}, Amaury H.~M.~J. and {Udry}, Stephane and {Vines}, Jose I. and {Watson}, Christopher A. and {West}, Richard G. and {Wheatley}, Peter J. and {Z{\'u}{\~n}iga-Fern{\'a}ndez}, Sebasti{\'a}n},
        title = "{NGTS-28Ab: a short period transiting brown dwarf}",
      journal = {\mnras},
         year = 2024,
        month = may,
       volume = {530},
       number = {1},
        pages = {318-339},
          doi = {10.1093/mnras/stae508},
archivePrefix = {arXiv},
       eprint = {2402.09943},
 primaryClass = {astro-ph.EP},
       adsurl = {https://ui.adsabs.harvard.edu/abs/2024MNRAS.530..318H}
}

@ARTICLE{Dalba2024,
       author = {{Dalba}, Paul A. and {Kane}, Stephen R. and {Isaacson}, Howard and {Fulton}, Benjamin and {Howard}, Andrew W. and {Schwieterman}, Edward W. and {Thorngren}, Daniel P. and {Fortney}, Jonathan and {Vowell}, Noah and {Beard}, Corey and {Blunt}, Sarah and {Brinkman}, Casey L. and {Chontos}, Ashley and {Dai}, Fei and {Giacalone}, Steven and {Hill}, Michelle L. and {Kosiarek}, Molly and {Lubin}, Jack and {Mayo}, Andrew W. and {Mo{\v{c}}nik}, Teo and {Akana Murphy}, Joseph M. and {Petigura}, Erik A. and {Rice}, Malena and {Rubenzahl}, Ryan A. and {Van Zandt}, Judah and {Weiss}, Lauren M. and {Dragomir}, Diana and {Kipping}, David and {Payne}, Matthew J. and {Roy}, Arpita and {Teachey}, Alex and {Villanueva}, Steven},
        title = "{Giant Outer Transiting Exoplanet Mass (GOT 'EM) Survey. IV. Long-term Doppler Spectroscopy for 11 Stars Thought to Host Cool Giant Exoplanets}",
      journal = {\apjs},
         year = 2024,
        month = mar,
       volume = {271},
       number = {1},
          eid = {16},
        pages = {16},
          doi = {10.3847/1538-4365/ad18c3},
archivePrefix = {arXiv},
       eprint = {2401.03021},
 primaryClass = {astro-ph.EP},
       adsurl = {https://ui.adsabs.harvard.edu/abs/2024ApJS..271...16D}
}

@ARTICLE{Jones2024,
       author = {{Jones}, Mat{\'\i}as I. and {Reinarz}, Yared and {Brahm}, Rafael and {Tala Pinto}, Marcelo and {Eberhardt}, Jan and {Rojas}, Felipe and {Triaud}, Amaury H.~M.~J. and {Gupta}, Arvind F. and {Ziegler}, Carl and {Hobson}, Melissa J. and {Jord{\'a}n}, Andr{\'e}s and {Henning}, Thomas and {Trifonov}, Trifon and {Schlecker}, Martin and {Espinoza}, N{\'e}stor and {Torres-Miranda}, Pascal and {Sarkis}, Paula and {Ulmer-Moll}, Sol{\`e}ne and {Lendl}, Monika and {Uzundag}, Murat and {Moyano}, Maximiliano and {Hesse}, Katharine and {Caldwell}, Douglas A. and {Shporer}, Avi and {Lund}, Michael B. and {Jenkins}, Jon M. and {Seager}, Sara and {Winn}, Joshua N. and {Ricker}, George R. and {Burke}, Christopher J. and {Figueira}, Pedro and {Psaridi}, Angelica and {Al Moulla}, Khaled and {Mounzer}, Dany and {Standing}, Matthew R. and {Martin}, David V. and {Dransfield}, Georgina and {Baycroft}, Thomas and {Dragomir}, Diana and {Boyle}, Gavin and {Suc}, Vincent and {Mann}, Andrew W. and {Timmermans}, Mathilde and {Ducrot}, Elsa and {Hooton}, Matthew J. and {Zu{\~n}iga-Fern{\'a}ndez}, Sebasti{\'a}n and {Sebastian}, Daniel and {Gillon}, Michael and {Queloz}, Didier and {Carson}, Joe and {Lissauer}, Jack J.},
        title = "{A long-period transiting substellar companion in the super-Jupiters to brown dwarfs mass regime and a prototypical warm-Jupiter detected by TESS}",
      journal = {\aap},
         year = 2024,
        month = mar,
       volume = {683},
          eid = {A192},
        pages = {A192},
          doi = {10.1051/0004-6361/202348147},
archivePrefix = {arXiv},
       eprint = {2401.09657},
 primaryClass = {astro-ph.EP},
       adsurl = {https://ui.adsabs.harvard.edu/abs/2024A&A...683A.192J}
}

@ARTICLE{El-Badry2023,
       author = {{El-Badry}, Kareem and {Burdge}, Kevin B. and {van Roestel}, Jan and {Rodriguez}, Antonio C.},
        title = "{A transiting brown dwarf in a 2 hour orbit}",
      journal = {The Open Journal of Astrophysics},
         year = 2023,
        month = sep,
       volume = {6},
          eid = {33},
        pages = {33},
          doi = {10.21105/astro.2307.15729},
archivePrefix = {arXiv},
       eprint = {2307.15729},
 primaryClass = {astro-ph.SR},
       adsurl = {https://ui.adsabs.harvard.edu/abs/2023OJAp....6E..33E}
}

@ARTICLE{Lin2023,
       author = {{Lin}, Zitao and {Gan}, Tianjun and {Wang}, Sharon X. and {Shporer}, Avi and {Rabus}, Markus and {Zhou}, George and {Psaridi}, Angelica and {Bouchy}, Fran{\c{c}}ois and {Bieryla}, Allyson and {Latham}, David W. and {Mao}, Shude and {Stassun}, Keivan G. and {Hellier}, Coel and {Howell}, Steve B. and {Ziegler}, Carl and {Caldwell}, Douglas A. and {Clark}, Catherine A. and {Collins}, Karen A. and {Curtis}, Jason L. and {Faherty}, Jacqueline K. and {Gnilka}, Crystal L. and {Grunblatt}, Samuel K. and {Jenkins}, Jon M. and {Johnson}, Marshall C. and {Law}, Nicholas and {Lendl}, Monika and {Littlefield}, Colin and {Lund}, Michael B. and {Lund}, Mikkel N. and {Mann}, Andrew W. and {McDermott}, Scott and {Mishra}, Lokesh and {Mounzer}, Dany and {Paegert}, Martin and {Pritchard}, Tyler and {Ricker}, George R. and {Seager}, Sara and {Srdoc}, Gregor and {Sun}, Qinghui and {Tang}, Jiaxin and {Udry}, St{\'e}phane and {Vanderspek}, Roland and {Watanabe}, David and {Winn}, Joshua N. and {Yu}, Jie},
        title = "{Three low-mass companions around aged stars discovered by TESS}",
      journal = {\mnras},
         year = 2023,
        month = aug,
       volume = {523},
       number = {4},
        pages = {6162-6185},
          doi = {10.1093/mnras/stad1745},
archivePrefix = {arXiv},
       eprint = {2210.13939},
 primaryClass = {astro-ph.SR},
       adsurl = {https://ui.adsabs.harvard.edu/abs/2023MNRAS.523.6162L}
}

@ARTICLE{Palle2021,
       author = {{Palle}, E. and {Luque}, R. and {Zapatero Osorio}, M.~R. and {Parviainen}, H. and {Ikoma}, M. and {Tabernero}, H.~M. and {Zechmeister}, M. and {Mustill}, A.~J. and {Bejar}, V.~S.~J. and {Narita}, N. and {Murgas}, F.},
        title = "{ESPRESSO mass determination of TOI-263b: an extreme inhabitant of the brown dwarf desert}",
      journal = {\aap},
         year = 2021,
        month = jun,
       volume = {650},
          eid = {A55},
        pages = {A55},
          doi = {10.1051/0004-6361/202039937},
archivePrefix = {arXiv},
       eprint = {2103.11150},
 primaryClass = {astro-ph.EP},
       adsurl = {https://ui.adsabs.harvard.edu/abs/2021A&A...650A..55P}
}
\bibliographystyle{aasjournal}

\begin{longrotatetable}
\begin{deluxetable*}{lcccccccccc}
\tablecaption{Parameters table for the 72 known transiting brown dwarf systems as of August 2026. For our study, we only use parameters for systems with host $T_{\rm eff} \ge 4000$K (nominal AFGK stars). We denote systems for which the host star age was determined using the MIST \citep{mist1, mist2, mist3} framework in an effort to curate a uniformly analyzed sample. Observed and model-predicted brown dwarf radius values are shown in Table \ref{tab:results}.}\label{tab:parameters}
\tablehead{
  \colhead{Name} & \colhead{$M_b$ (\mj)} & \colhead{Period (days)} & \colhead{$T_{\rm eff}$ (K)} & \colhead{$M_\star$ (\msun)} & \colhead{$R_\star$ (\rsun)} & \colhead{Age (Gyr)} & \colhead{[Fe/H]} & \colhead{e} & \colhead{Tool} & \colhead{Ref.}
}
\startdata
TOI-4987b & $12.37^{+0.87}_{-0.92}$ & 4.2889731 & $6935^{+90}_{-90}$ & $1.41^{+0.05}_{-0.05}$ & $2.35^{+0.08}_{-0.08}$ & $9.35^{+0.05}_{-0.05}$ & $-0.34{\pm 0.05}$ & $0.07{\pm 0.01}$ & -- & \cite{Subjak2024} \\
TIC4672985b & $12.74^{+1.01}_{-1.01}$ & 69.048 & $5757^{+65}_{-72}$ & $1.01^{+0.03}_{-0.03}$ & $1.15^{+0.01}_{-0.01}$ & $7.71^{+1.46}_{-1.45}$ & $0.14{\pm 0.05}$ & $0.02{\pm 0.00}$ & -- & \cite{Jones2024} \\
TOI-4603b & $12.89^{+0.57}_{-0.58}$ & 7.24599 & $6264^{+94}_{-95}$ & $1.76^{+0.06}_{-0.06}$ & $2.74^{+0.05}_{-0.05}$ & $1.64^{+0.24}_{-0.30}$ & $0.34{\pm 0.04}$ & $0.33{\pm 0.02}$ & MIST & \cite{Khandelwal2023} \\
HATS-70b & $12.90^{+1.80}_{-1.60}$ & 1.888 & $7930^{+630}_{-800}$ & $1.78^{+0.12}_{-0.12}$ & $1.88^{+0.06}_{-0.07}$ & $0.81^{+0.50}_{-0.33}$ & $0.04{\pm 0.11}$ & $0.18{\pm 0.00}$ & -- & \cite{Zhou2019} \\
TOI-201c & $14.20^{+1.00}_{-1.20}$ & 2800.0 & $6462^{+134}_{-134}$ & $1.32^{+0.03}_{-0.03}$ & $1.34^{+0.02}_{-0.01}$ & $0.87^{+0.46}_{-0.49}$ & $0.24{\pm 0.04}$ & $0.64{\pm 0.02}$ & -- & \cite{Mireles2026} \\
TIC52059926b & $16.90^{+1.20}_{-1.10}$ & 175.532 & $4479^{+52}_{-52}$ & $0.73^{+0.04}_{-0.04}$ & $0.72^{+0.02}_{-0.02}$ & $8.20^{+5.20}_{-5.50}$ & $-0.07{\pm 0.10}$ & $0.51{\pm 0.03}$ & -- & \cite{Subjak2026} \\
TOI-1278b & $18.50^{+0.50}_{-0.50}$ & 14.47567 & $3799^{+42}_{-42}$ & $0.54^{+0.02}_{-0.02}$ & $0.57^{+0.01}_{-0.01}$ & $4.50^{+3.10}_{-3.10}$ & $0.00{\pm 0.09}$ & $0.01{\pm 0.00}$ & -- & \cite{Artigau2021} \\
Kepler-39b & $19.00^{+1.30}_{-1.30}$ & 21.08701 & $6290^{+120}_{-100}$ & $1.20^{+0.07}_{-0.09}$ & $1.26^{+0.03}_{-0.03}$ & $2.20^{+2.20}_{-1.50}$ & $0.07{\pm 0.14}$ & $0.07{\pm 0.04}$ & MIST & \cite{Bonomo2015} \\
TIC9344899b & $19.40^{+1.90}_{-1.80}$ & 8.5821566 & $5703^{+69}_{-69}$ & $0.98^{+0.08}_{-0.08}$ & $1.06^{+0.03}_{-0.03}$ & $6.10^{+4.10}_{-2.90}$ & $0.10{\pm 0.10}$ & $0.03{\pm 0.02}$ & -- & \cite{Subjak2026} \\
GPX-1b & $19.70^{+1.60}_{-1.60}$ & 1.744579 & $7000^{+200}_{-200}$ & $1.68^{+0.10}_{-0.10}$ & $1.56^{+0.10}_{-0.10}$ & $0.27^{+0.09}_{-0.15}$ & $0.35{\pm 0.10}$ & $0.00{\pm 0.00}$ & -- & \cite{Benni2020} \\
TOI-5882b & $22.01^{+0.72}_{-0.61}$ & 7.148972 & $5920^{+210}_{-210}$ & $1.33^{+0.07}_{-0.06}$ & $2.26^{+0.05}_{-0.07}$ & $4.11^{+0.52}_{-0.66}$ & $0.18{\pm 0.15}$ & $0.03{\pm 0.04}$ & MIST & \cite{Vowell2025} \\
TOI-1994b & $22.10^{+2.60}_{-2.50}$ & 4.033714 & $7700^{+720}_{-410}$ & $1.86^{+0.18}_{-0.17}$ & $2.30^{+0.13}_{-0.12}$ & $0.94^{+0.33}_{-0.31}$ & $-0.01{\pm 0.42}$ & $0.34{\pm 0.06}$ & MIST & \cite{Page2024} \\
CoRoT-3b & $22.32^{+0.84}_{-1.00}$ & 4.25636 & $6710^{+140}_{-140}$ & $1.44^{+0.08}_{-0.09}$ & $1.66^{+0.08}_{-0.07}$ & $1.58^{+0.80}_{-0.50}$ & $-0.04{\pm 0.08}$ & $0.01{\pm 0.02}$ & MIST & \cite{Deleuil2008} \\
TOI-6884b & $26.32^{+0.98}_{-0.93}$ & 4.808264 & $6330^{+180}_{-160}$ & $1.41^{+0.07}_{-0.07}$ & $1.84^{+0.07}_{-0.07}$ & $2.61^{+0.78}_{-0.75}$ & $0.09{\pm 0.07}$ & $0.07{\pm 0.01}$ & MIST & \cite{Khandelwal2026} \\
TOI-5422b & $27.70^{+1.10}_{-1.40}$ & 5.377219 & $5744^{+38}_{-39}$ & $1.05^{+0.06}_{-0.08}$ & $1.48^{+0.42}_{-0.05}$ & $8.20^{+2.40}_{-2.40}$ & $-0.01{\pm 0.04}$ & $0.09{\pm 0.00}$ & MIST & \cite{Zhang2026} \\
KELT-1b & $27.93^{+0.94}_{-0.99}$ & 1.217523 & $6520^{+49}_{-49}$ & $1.39^{+0.07}_{-0.07}$ & $1.49^{+0.04}_{-0.03}$ & $1.30^{+0.75}_{-0.58}$ & $0.07{\pm 0.08}$ & $0.01{\pm 0.01}$ & MIST & \cite{Siverd2012} \\
TOI-4776b & $32.00^{+1.80}_{-1.90}$ & 10.413815 & $6011^{+33}_{-33}$ & $1.06^{+0.07}_{-0.07}$ & $1.22^{+0.04}_{-0.05}$ & $5.40^{+2.20}_{-2.80}$ & $-0.05{\pm 0.05}$ & $0.01{\pm 0.01}$ & MIST & \cite{Zhang2026} \\
NLTT41135b & $33.70^{+2.80}_{-2.60}$ & 2.889 & $3230^{+130}_{-130}$ & $0.19^{+0.03}_{-0.02}$ & $0.21^{+0.02}_{-0.01}$ & $10.00^{+3.00}_{-3.00}$ & $-0.25{\pm 0.25}$ & $0.02{\pm 0.00}$ & -- & \cite{Irwin2010} \\
CWW89Ab & $39.21^{+0.91}_{-1.10}$ & 5.2926 & $5755^{+49}_{-49}$ & $1.10^{+0.04}_{-0.04}$ & $1.03^{+0.02}_{-0.02}$ & $2.76^{+0.61}_{-0.61}$ & $0.20{\pm 0.09}$ & $0.19{\pm 0.00}$ & MIST & \cite{Nowak2017} \\
WASP-128b & $39.26^{+0.88}_{-1.00}$ & 2.208825 & $6081^{+78}_{-50}$ & $1.21^{+0.04}_{-0.05}$ & $1.18^{+0.02}_{-0.02}$ & $0.95^{+1.00}_{-0.63}$ & $0.12{\pm 0.09}$ & $0.00{\pm 0.00}$ & MIST & \cite{Hodzic2018} \\
KOI-205b & $39.70^{+2.10}_{-1.80}$ & 11.72021 & $5238^{+87}_{-60}$ & $0.88^{+0.05}_{-0.04}$ & $0.90^{+0.02}_{-0.03}$ & $10.20^{+2.60}_{-4.30}$ & $0.15{\pm 0.14}$ & $0.03{\pm 0.02}$ & MIST & \cite{Diaz2013} \\
TOI-5610b & $40.40^{+1.00}_{-1.00}$ & 7.95346 & $3618^{+59}_{-59}$ & $0.53^{+0.02}_{-0.02}$ & $0.52^{+0.02}_{-0.02}$ & $10.00^{+2.60}_{-3.90}$ & $-0.42{\pm 0.16}$ & $0.35{\pm 0.01}$ & MIST & \cite{Larsen2025} \\
TOI-1406b & $46.00^{+2.60}_{-2.70}$ & 10.574 & $6290^{+100}_{-100}$ & $1.18^{+0.08}_{-0.09}$ & $1.35^{+0.03}_{-0.03}$ & $3.20^{+2.20}_{-1.60}$ & $-0.08{\pm 0.09}$ & $0.00{\pm 0.00}$ & MIST & \cite{Carmichael2020} \\
TOI-3755b & $47.10^{+2.10}_{-2.00}$ & 5.543744 & $5630^{+170}_{-170}$ & $1.04^{+0.07}_{-0.07}$ & $1.04^{+0.04}_{-0.04}$ & $4.90^{+4.90}_{-3.50}$ & $0.33{\pm 0.10}$ & $0.00{\pm 0.00}$ & MIST & \cite{Vowell2025} \\
HIP61637b & $47.80^{+1.50}_{-1.40}$ & 6.829104 & $9180^{+240}_{-230}$ & $2.86^{+0.12}_{-0.11}$ & $4.33^{+0.17}_{-0.13}$ & $0.40^{+0.05}_{-0.04}$ & $0.04{\pm 0.12}$ & $0.05{\pm 0.01}$ & MIST & \cite{Ephremidze2026} \\
EPIC212036875b & $52.30^{+1.90}_{-1.90}$ & 5.1699 & $6238^{+59}_{-60}$ & $1.29^{+0.07}_{-0.06}$ & $1.50^{+0.03}_{-0.03}$ & $2.70^{+0.98}_{-0.84}$ & $0.01{\pm 0.10}$ & $0.13{\pm 0.00}$ & MIST & \cite{Persson2019} \\
TOI-852b & $53.70^{+1.40}_{-1.30}$ & 4.94563 & $5750^{+84}_{-81}$ & $1.29^{+0.03}_{-0.03}$ & $1.72^{+0.03}_{-0.04}$ & $4.04^{+0.68}_{-0.76}$ & $0.34{\pm 0.08}$ & $0.00{\pm 0.00}$ & MIST & \cite{Carmichael2021} \\
TOI-503b & $53.70^{+1.20}_{-1.20}$ & 3.677086 & $7650^{+140}_{-160}$ & $1.80^{+0.06}_{-0.06}$ & $1.70^{+0.05}_{-0.04}$ & $0.18^{+0.17}_{-0.11}$ & $0.60{\pm 0.09}$ & $0.00{\pm 0.00}$ & MIST & \cite{Subjak2020} \\
TOI-3577b & $53.80^{+2.20}_{-1.90}$ & 5.266759 & $5920^{+210}_{-210}$ & $1.11^{+0.07}_{-0.06}$ & $1.75^{+0.07}_{-0.07}$ & $6.80^{+1.80}_{-1.30}$ & $-0.03{\pm 0.07}$ & $0.01{\pm 0.00}$ & MIST & \cite{Vowell2025} \\
TOI-2844b & $54.00^{+4.90}_{-5.10}$ & 3.5524204 & $6910^{+210}_{-210}$ & $1.58^{+0.07}_{-0.07}$ & $1.78^{+0.09}_{-0.08}$ & $1.08^{+0.52}_{-0.42}$ & $0.06{\pm 0.09}$ & $0.42{\pm 0.04}$ & MIST & \cite{Vowell2025} \\
AD3116b & $54.60^{+6.80}_{-6.80}$ & 1.982795 & $3165^{+100}_{-100}$ & $0.28^{+0.03}_{-0.03}$ & $0.29^{+0.02}_{-0.02}$ & $0.62^{+0.02}_{-0.02}$ & $0.17{\pm 0.20}$$^\ddagger$ & $0.14{\pm 0.04}$ & MIST & \cite{Gillen2017} \\
CoRoT-33b & $59.00^{+1.80}_{-1.70}$ & 5.819143 & $5225^{+80}_{-80}$ & $0.86^{+0.04}_{-0.04}$ & $0.94^{+0.14}_{-0.08}$ & $4.60^{+7.40}_{-0.60}$ & $0.44{\pm 0.10}$ & $0.07{\pm 0.00}$ & -- & \cite{Csizmadia2015} \\
RIK72b & $59.20^{+6.80}_{-6.70}$ & 97.76 & $3349^{+142}_{-142}$ & $0.44^{+0.04}_{-0.04}$ & $0.96^{+0.10}_{-0.10}$ & $0.01^{+0.00}_{-0.00}$ & $0.00{\pm 0.20}$$^\ddagger$ & $0.11{\pm 0.01}$ & -- & \cite{David2019} \\
TOI-811b & $59.90^{+13.00}_{-8.60}$ & 25.16551 & $6107^{+77}_{-77}$ & $1.32^{+0.05}_{-0.07}$ & $1.27^{+0.06}_{-0.09}$ & $0.09^{+0.06}_{-0.03}$ & $0.40{\pm 0.09}$ & $0.41{\pm 0.05}$ & MIST & \cite{Carmichael2021} \\
TOI-7019b & $61.30^{+2.10}_{-2.10}$ & 48.2592 & $5800^{+100}_{-100}$ & $0.78^{+0.01}_{-0.01}$ & $0.92^{+0.01}_{-0.01}$ & $13.50^{+1.00}_{-1.00}$ & $-0.79{\pm 0.05}$ & $0.40{\pm 0.00}$ & -- & \cite{Adams2026} \\
TOI-263b & $61.60^{+4.00}_{-4.00}$ & 0.5568 & $3471^{+100}_{-100}$ & $0.44^{+0.03}_{-0.03}$ & $0.44^{+0.03}_{-0.03}$ & $10.00^{+3.00}_{-7.00}$ & $0.00{\pm 0.20}$$^\ddagger$ & $0.02{\pm 0.00}$ & -- & \cite{Palle2021} \\
WASP-30b & $61.70^{+1.50}_{-1.10}$ & 4.156775 & $6208^{+85}_{-51}$ & $1.23^{+0.05}_{-0.03}$ & $1.42^{+0.04}_{-0.03}$ & $4.30^{+2.40}_{-1.60}$ & $0.03{\pm 0.09}$ & $0.00{\pm 0.00}$ & MIST & \cite{Triaud2013} \\
LHS6343c & $62.90^{+2.30}_{-2.30}$ & 12.713 & $3130^{+20}_{-20}$ & $0.37^{+0.01}_{-0.01}$ & $0.38^{+0.01}_{-0.01}$ & $2.00^{+10.00}_{-1.00}$ & $0.04{\pm 0.08}$ & $0.06{\pm 0.03}$ & -- & \cite{Johnson2011} \\
TOI-569b & $63.80^{+1.00}_{-1.00}$ & 6.5562 & $5695^{+76}_{-92}$ & $1.20^{+0.03}_{-0.06}$ & $1.48^{+0.03}_{-0.03}$ & $4.70^{+1.30}_{-1.30}$ & $0.39{\pm 0.08}$ & $0.00{\pm 0.00}$ & MIST & \cite{Carmichael2020} \\
CoRoT-15b & $64.00^{+4.70}_{-5.00}$ & 3.06012 & $6340^{+180}_{-200}$ & $1.29^{+0.11}_{-0.12}$ & $1.40^{+0.14}_{-0.09}$ & $2.10^{+2.00}_{-1.30}$ & $0.09{\pm 0.20}$$^\ddagger$ & $0.04{\pm 0.04}$ & MIST & \cite{Bouchy2011} \\
TOI-2119b & $64.40^{+2.20}_{-2.30}$ & 7.2008 & $3647^{+48}_{-48}$ & $0.53^{+0.02}_{-0.02}$ & $0.50^{+0.01}_{-0.01}$ & $1.17^{+1.15}_{-0.06}$ & $0.08{\pm 0.08}$ & $0.34{\pm 0.01}$ & MIST & \cite{Carmichael2022} \\
KOI-415b & $64.80^{+6.20}_{-2.00}$ & 166.7878 & $5783^{+84}_{-80}$ & $0.93^{+0.14}_{-0.04}$ & $1.35^{+0.04}_{-0.04}$ & $8.80^{+2.80}_{-2.90}$ & $-0.24{\pm 0.10}$ & $0.70{\pm 0.00}$ & MIST & \cite{Moutou2013} \\
TOI-1982b & $65.85^{+2.75}_{-2.72}$ & 17.17245 & $6325^{+110}_{-110}$ & $1.41^{+0.08}_{-0.08}$ & $1.51^{+0.05}_{-0.05}$ & $3.60^{+1.50}_{-1.50}$ & $-0.10{\pm 0.09}$ & $0.27{\pm 0.01}$ & -- & \cite{Psaridi2022} \\
KOI-3886b & $66.10^{+4.10}_{-3.20}$ & 5.566513 & $5600^{+100}_{-100}$ & $1.61^{+0.09}_{-0.09}$ & $3.61^{+0.11}_{-0.12}$ & $2.05^{+0.56}_{-0.28}$ & $0.14{\pm 0.07}$ & $0.00{\pm 0.00}$ & -- & \cite{Lillo-Box2021} \\
TOI-4737b & $66.30^{+2.70}_{-3.10}$ & 9.320278 & $6160^{+200}_{-210}$ & $1.34^{+0.08}_{-0.09}$ & $1.62^{+0.07}_{-0.07}$ & $3.00^{+1.60}_{-1.30}$ & $0.24{\pm 0.11}$ & $0.01{\pm 0.00}$ & MIST & \cite{Vowell2025} \\
TOI-629b & $66.98^{+2.96}_{-2.95}$ & 8.718 & $9100^{+200}_{-200}$ & $2.16^{+0.13}_{-0.13}$ & $2.37^{+0.11}_{-0.11}$ & $0.32^{+0.13}_{-0.13}$ & $0.10{\pm 0.15}$ & $0.30{\pm 0.01}$ & MIST & \cite{Psaridi2022} \\
TOI-2543b & $67.62^{+3.45}_{-3.45}$ & 7.542776 & $6060^{+82}_{-82}$ & $1.29^{+0.08}_{-0.08}$ & $1.86^{+0.15}_{-0.15}$ & $5.60^{+0.90}_{-0.90}$ & $-0.28{\pm 0.10}$ & $0.01{\pm 0.00}$ & -- & \cite{Psaridi2022} \\
TIC63921468b & $67.70^{+3.30}_{-3.30}$ & 131.331 & $6442^{+69}_{-69}$ & $1.52^{+0.05}_{-0.05}$ & $2.35^{+0.05}_{-0.05}$ & $2.10^{+0.20}_{-0.20}$ & $-0.22{\pm 0.10}$ & $0.18{\pm 0.01}$ & -- & \cite{Subjak2026} \\
TOI-5389Ab & $68.00^{+2.20}_{-2.10}$ & 10.40046 & $3569^{+59}_{-59}$ & $0.43^{+0.02}_{-0.02}$ & $0.42^{+0.02}_{-0.02}$ & $10.00^{+2.60}_{-4.00}$ & $-0.15{\pm 0.16}$ & $0.10{\pm 0.01}$ & -- & \cite{Larsen2025} \\
HIP33609b & $68.00^{+7.40}_{-7.10}$ & 39.47181 & $10400^{+800}_{-660}$ & $2.38^{+0.10}_{-0.10}$ & $1.86^{+0.09}_{-0.08}$ & $0.15^{+0.02}_{-0.02}$ & $-0.01{\pm 0.20}$ & $0.56{\pm 0.03}$ & -- & \cite{Vowell2023} \\
LP261-75b & $68.09^{+2.10}_{-2.10}$ & 1.882 & $3100^{+50}_{-50}$ & $0.30^{+0.01}_{-0.01}$ & $0.31^{+0.01}_{-0.01}$ & $10.00^{+3.00}_{-7.00}$ & $0.00{\pm 0.20}$$^\ddagger$ & $0.01{\pm 0.00}$ & -- & \cite{Irwin2018} \\
NGTS-28Ab & $69.00^{+5.30}_{-4.80}$ & 1.254145 & $3626^{+44}_{-47}$ & $0.56^{+0.02}_{-0.02}$ & $0.59^{+0.03}_{-0.03}$ & $6.99^{+5.09}_{-6.49}$ & $-0.14{\pm 0.17}$ & $0.04{\pm 0.01}$ & -- & \cite{Henderson2024a} \\
NGTS-19b & $69.50^{+5.70}_{-5.40}$ & 17.8397 & $4716^{+39}_{-28}$ & $0.81^{+0.04}_{-0.04}$ & $0.90^{+0.04}_{-0.04}$ & $8.50^{+3.20}_{-6.00}$ & $0.11{\pm 0.07}$ & $0.38{\pm 0.01}$ & -- & \cite{Acton2021} \\
TOI-2336b & $69.90^{+2.30}_{-2.30}$ & 7.71198 & $6550^{+100}_{-84}$ & $1.41^{+0.08}_{-0.08}$ & $1.78^{+0.06}_{-0.06}$ & $2.40^{+0.50}_{-0.50}$ & $0.00{\pm 0.03}$ & $0.01{\pm 0.01}$ & -- & \cite{Lin2023} \\
EPIC201702477b & $70.90^{+2.60}_{-2.40}$ & 40.73746 & $5542^{+62}_{-70}$ & $0.95^{+0.05}_{-0.05}$ & $1.01^{+0.03}_{-0.03}$ & $9.70^{+2.90}_{-4.90}$ & $0.01{\pm 0.03}$ & $0.23{\pm 0.00}$ & MIST & \cite{Bayliss2017} \\
CoRoT-34b & $71.40^{+8.90}_{-8.60}$ & 2.11853 & $7820^{+160}_{-160}$ & $1.66^{+0.08}_{-0.15}$ & $1.85^{+0.29}_{-0.25}$ & $1.09^{+0.19}_{-0.21}$ & $-0.20{\pm 0.20}$ & $0.00{\pm 0.00}$ & -- & \cite{Sebastian2022} \\
TOI-7154b & $71.70^{+2.40}_{-2.20}$ & 8.860073 & $5564^{+100}_{-110}$ & $0.94^{+0.05}_{-0.04}$ & $0.95^{+0.03}_{-0.03}$ & $7.20^{+3.90}_{-3.60}$ & $0.15{\pm 0.08}$ & $0.25{\pm 0.00}$ & MIST & \cite{Das2026} \\
TOI-2533b & $72.00^{+3.00}_{-3.00}$ & 6.6847 & $6180^{+80}_{-60}$ & $1.02^{+0.06}_{-0.07}$ & $1.11^{+0.01}_{-0.01}$ & $4.26^{+2.18}_{-1.74}$ & $-0.30{\pm 0.20}$ & $0.20{\pm 0.13}$ & -- & \cite{Schmidt2023} \\
TOI-6508b & $72.50^{+7.60}_{-5.10}$ & 18.99265922 & $3003^{+69}_{-71}$ & $0.17^{+0.02}_{-0.02}$ & $0.20^{+0.01}_{-0.01}$ & $7.00^{+0.50}_{-5.50}$ & $-0.22{\pm 0.08}$ & $0.28{\pm 0.08}$ & -- & \cite{Barkaoui2025} \\
TOI-2490b & $73.60^{+2.40}_{-2.40}$ & 60.33 & $5558^{+80}_{-80}$ & $1.00^{+0.03}_{-0.02}$ & $1.10^{+0.01}_{-0.01}$ & $7.90^{+1.50}_{-1.80}$ & $0.32{\pm 0.05}$ & $0.78{\pm 0.00}$ & -- & \cite{Henderson2024b} \\
NGTS-7Ab & $75.50^{+3.00}_{-13.00}$ & 0.675 & $3359^{+106}_{-89}$ & $0.24^{+0.03}_{-0.03}$ & $0.61^{+0.06}_{-0.06}$ & $0.06^{+0.08}_{-0.03}$ & $0.00{\pm 0.20}$$^\ddagger$ & $0.00{\pm 0.00}$ & -- & \cite{Jackman2019} \\
TIC13344668b & $75.70^{+5.40}_{-5.00}$ & 141.77 & $4444^{+57}_{-57}$ & $0.70^{+0.03}_{-0.03}$ & $0.69^{+0.02}_{-0.02}$ & $2.70^{+7.80}_{-2.20}$ & $-0.18{\pm 0.10}$ & $0.73{\pm 0.01}$ & -- & \cite{Subjak2026} \\
TOI-5375b & $77.00^{+8.00}_{-8.00}$ & 1.721564 & $3885^{+25}_{-25}$ & $0.64^{+0.10}_{-0.10}$ & $0.62^{+0.10}_{-0.10}$ & $2.00^{+1.50}_{-1.50}$ & $0.26{\pm 0.04}$ & $0.00{\pm 0.00}$ & -- & \cite{Maldonado2023} \\
TOI-148b & $77.10^{+5.80}_{-5.80}$ & 4.87 & $5900^{+140}_{-140}$ & $0.97^{+0.12}_{-0.12}$ & $1.20^{+0.07}_{-0.05}$ & $7.70^{+3.70}_{-3.70}$ & $-0.24{\pm 0.25}$ & $0.01{\pm 0.00}$ & MIST & \cite{Grieves2021} \\
TOI-2521b & $77.50^{+3.30}_{-3.30}$ & 5.56306 & $5600^{+100}_{-74}$ & $1.10^{+0.07}_{-0.07}$ & $1.77^{+0.07}_{-0.07}$ & $10.10^{+1.10}_{-1.10}$ & $-0.30{\pm 0.30}$ & $0.04{\pm 0.00}$ & -- & \cite{Lin2023} \\
Kepler-503b & $78.60^{+3.10}_{-3.10}$ & 7.25845 & $5670^{+100}_{-110}$ & $1.15^{+0.05}_{-0.04}$ & $1.76^{+0.08}_{-0.07}$ & $6.70^{+1.00}_{-0.90}$ & $0.17{\pm 0.05}$ & $0.03{\pm 0.01}$ & MIST & \cite{Canas2018} \\
Kepler-807b & $79.80^{+3.40}_{-3.30}$ & 117.93116 & $5994^{+78}_{-78}$ & $1.07^{+0.07}_{-0.07}$ & $1.20^{+0.05}_{-0.04}$ & $5.40^{+2.90}_{-2.50}$ & $0.04{\pm 0.05}$ & $0.69{\pm 0.00}$ & MIST & \cite{Dalba2024} \\
TOI-587b & $79.90^{+5.30}_{-5.10}$ & 8.04248 & $9780^{+200}_{-200}$ & $2.32^{+0.11}_{-0.10}$ & $2.10^{+0.06}_{-0.05}$ & $0.20^{+0.10}_{-0.10}$ & $0.00{\pm 0.10}$ & $0.00{\pm 0.00}$ & MIST & \cite{Grieves2021} \\
ZTFJ2020+5033 & $80.10^{+1.60}_{-1.60}$ & 0.07928 & $2856^{+100}_{-100}$ & $0.13^{+0.00}_{-0.00}$ & $0.18^{+0.00}_{-0.00}$ & $10.00^{+3.00}_{-7.00}$ & $0.00{\pm 0.20}$$^\ddagger$ & $0.00{\pm 0.00}$ & -- & \cite{El-Badry2023} \\
KOI-189b & $80.40^{+2.50}_{-2.30}$ & 30.36 & $4973^{+84}_{-40}$ & $0.80^{+0.04}_{-0.03}$ & $0.77^{+0.01}_{-0.01}$ & $6.40^{+4.50}_{-4.10}$ & $0.04{\pm 0.14}$ & $0.27{\pm 0.00}$ & MIST & \cite{Diaz2014} \\
TOI-1712b & $82.00^{+7.00}_{-7.00}$ & 3.56663 & $6860^{+40}_{-30}$ & $1.63^{+0.01}_{-0.02}$ & $3.10^{+0.07}_{-0.10}$ & $1.62^{+0.05}_{-0.03}$ & $-0.20{\pm 0.10}$ & $0.09{\pm 0.07}$ & -- & \cite{Schmidt2023} \\
TOI-746b & $82.20^{+4.90}_{-4.90}$ & 10.98 & $5690^{+140}_{-140}$ & $0.94^{+0.13}_{-0.13}$ & $0.97^{+0.07}_{-0.05}$ & $6.50^{+4.30}_{-3.90}$ & $-0.02{\pm 0.23}$ & $0.20{\pm 0.00}$ & MIST & \cite{Grieves2021} \\
\enddata
\tablecomments{A complete table with orbital period, eccentricity, and stellar mass and radius is available separately online.\\$^\ddagger$Denotes a value from where the original study fixed Fe/H to solar or otherwise did not report an [Fe/H] value, in which case we substitute a broad uncertainty to [Fe/H].}
\end{deluxetable*}
\end{longrotatetable} 
\startlongtable
\begin{deluxetable}{lccccc}
\tablecaption{Observed and predicted radii for transiting brown dwarfs featured in this study. Numerical values are in \rj. Missing values in the M26 column are substituted with the Red Diamondback values for the purposes of estimating the trend in Figure \ref{fig:metalresid}. Objects are ordered by ascending mass.\label{tab:results}}
\tablehead{
  \colhead{Name} & \colhead{Observed} & \colhead{M26} & \colhead{Red Diamondback} & \colhead{$T_{{\rm eq}}$} & \colhead{$\log_{10}{F}$}
}
\startdata
TOI-4987b & $1.926^{+0.094}_{-0.094}$ & $1.105^{+0.001}_{-0.001}$ & $0.980^{+0.001}_{-0.001}$ & $1926 \pm 54$ & $9.49 \pm 0.05$ \\
TIC4672985b & $1.026^{+0.065}_{-0.067}$ & $0.998^{+0.006}_{-0.005}$ & $0.986^{+0.009}_{-0.005}$ & $489 \pm 17$ & $7.11 \pm 0.06$ \\
TOI-4603b & $1.042^{+0.035}_{-0.038}$ & $1.076^{+0.011}_{-0.006}$ & $1.038^{+0.007}_{-0.006}$ & $1035 \pm 25$ & $8.37 \pm 0.04$ \\
HATS-70b & $1.384^{+0.079}_{-0.074}$ & $1.292^{+0.084}_{-0.053}$ & $1.077^{+0.033}_{-0.036}$ & $2359 \pm 225$ & $9.83 \pm 0.17$ \\
TOI-201c & $0.993^{+0.017}_{-0.014}$ & $1.047^{+0.045}_{-0.017}$ & $1.048^{+0.019}_{-0.056}$ & $150 \pm 3$ & $4.86 \pm 0.04$ \\
TIC52059926b & $0.955^{+0.047}_{-0.051}$ & $0.956^{+0.030}_{-0.010}$ & $0.952^{+0.012}_{-0.034}$ & $283 \pm 8$ & $6.04 \pm 0.05$ \\
TOI-1278b & $1.090^{+0.240}_{-0.200}$ & $0.964^{+0.038}_{-0.012}$ & $0.956^{+0.012}_{-0.041}$ & $616 \pm 63$ & $7.52 \pm 0.18$ \\
Kepler-39b & $1.072^{+0.023}_{-0.023}$$^\dagger$& $0.987^{+0.045}_{-0.021}$ & $0.976^{+0.023}_{-0.056}$ & $786 \pm 16$ & $7.94 \pm 0.04$ \\
TIC9344899b & $0.817^{+0.036}_{-0.036}$ & $0.955^{+0.017}_{-0.012}$ & $0.942^{+0.012}_{-0.018}$ & $867 \pm 22$ & $8.11 \pm 0.04$ \\
GPX-1b & $1.470^{+0.100}_{-0.100}$ & $1.302^{+0.115}_{-0.028}$ & $1.117^{+0.040}_{-0.111}$ & $2224 \pm 102$ & $9.74 \pm 0.08$ \\
TOI-5882b & $1.023^{+0.038}_{-0.045}$ & $0.965^{+0.006}_{-0.004}$ & $0.939^{+0.004}_{-0.005}$ & $1018 \pm 43$ & $8.38 \pm 0.07$ \\
TOI-1994b & $1.220^{+0.082}_{-0.071}$ & $1.103^{+0.026}_{-0.016}$ & $1.001^{+0.017}_{-0.021}$ & $1657 \pm 134$ & $9.18 \pm 0.14$ \\
CoRoT-3b & $1.081^{+0.024}_{-0.024}$$^\dagger$ & $1.075^{+0.020}_{-0.021}$ & $0.970^{+0.018}_{-0.023}$ & $1391 \pm 34$ & $8.93 \pm 0.04$ \\
TOI-6884b & $0.927^{+0.051}_{-0.052}$ & $0.956^{+0.015}_{-0.009}$ & $0.932^{+0.011}_{-0.012}$ & $1177 \pm 46$ & $8.64 \pm 0.07$ \\
TOI-5422b & $0.815^{+0.026}_{-0.031}$ & $0.920^{+0.009}_{-0.007}$ & $0.886^{+0.007}_{-0.008}$ & $1008 \pm 19$ & $8.37 \pm 0.03$ \\
KELT-1b & $1.129^{+0.031}_{-0.027}$ & $1.124^{+0.038}_{-0.028}$ & $0.953^{+0.016}_{-0.046}$ & $2111 \pm 33$ & $9.65 \pm 0.03$ \\
TOI-4776b & $1.018^{+0.043}_{-0.048}$ & $0.888^{+0.023}_{-0.009}$ & $0.879^{+0.010}_{-0.029}$ & $942 \pm 22$ & $8.25 \pm 0.04$ \\
NLTT41135b & $1.130^{+0.270}_{-0.170}$ & $0.854^{+0.009}_{-0.006}$ & $0.853^{+0.006}_{-0.009}$ & $1066 \pm 111$ & $8.47 \pm 0.19$ \\
CWW89Ab & $1.000^{+0.016}_{-0.016}$$^\dagger$ & $0.898^{+0.013}_{-0.008}$ & $0.879^{+0.009}_{-0.018}$ & $1114 \pm 14$ & $8.53 \pm 0.02$ \\
WASP-128b & $0.995^{+0.014}_{-0.014}$$^\dagger$ & $1.004^{+0.114}_{-0.046}$ & $0.975^{+0.067}_{-0.108}$ & $1547 \pm 21$ & $9.11 \pm 0.02$ \\
KOI-205b & $0.821^{+0.011}_{-0.011}$$^\dagger$ & $0.835^{+0.014}_{-0.005}$ & $0.830^{+0.007}_{-0.015}$ & $731 \pm 13$ & $7.81 \pm 0.03$ \\
TOI-5610b & $0.887^{+0.031}_{-0.031}$ & $0.833^{+0.014}_{-0.005}$ & $0.827^{+0.007}_{-0.015}$ & $647 \pm 16$ & $7.54 \pm 0.04$ \\
TOI-1406b & $0.865^{+0.017}_{-0.017}$$^\dagger$ & $0.876^{+0.038}_{-0.022}$ & $0.857^{+0.024}_{-0.069}$ & $888 \pm 17$ & $8.15 \pm 0.03$ \\
TOI-3755b & $0.885^{+0.047}_{-0.047}$ & $0.851^{+0.066}_{-0.022}$ & $0.837^{+0.031}_{-0.100}$ & $1018 \pm 43$ & $8.39 \pm 0.07$ \\
HIP61637b & $1.149^{+0.049}_{-0.038}$ & $1.170^{+0.015}_{-0.022}$ & $1.040^{+0.001}_{-0.015}$ & $1497 \pm 50$ & $9.05 \pm 0.06$ \\
EPIC212036875b & $0.870^{+0.013}_{-0.013}$$^\dagger$ & $0.864^{+0.023}_{-0.015}$ & $0.868^{+0.015}_{-0.038}$ & $1105 \pm 14$ & $8.52 \pm 0.02$ \\
TOI-852b & $0.836^{+0.022}_{-0.022}$$^\dagger$ & $0.846^{+0.009}_{-0.008}$ & $0.839^{+0.011}_{-0.014}$ & $1014 \pm 20$ & $8.38 \pm 0.03$ \\
TOI-503b & $1.340^{+0.150}_{-0.260}$ & $1.247^{+0.231}_{-0.137}$ & $1.210^{+0.156}_{-0.303}$ & $1781 \pm 150$ & $9.36 \pm 0.15$ \\
TOI-3577b & $0.999^{+0.051}_{-0.053}$ & $0.824^{+0.008}_{-0.007}$ & $0.802^{+0.006}_{-0.017}$ & $1145 \pm 50$ & $8.59 \pm 0.08$ \\
TOI-2844b & $0.775^{+0.047}_{-0.043}$ & $0.969^{+0.050}_{-0.031}$ & $0.951^{+0.032}_{-0.036}$ & $1267 \pm 53$ & $8.69 \pm 0.08$ \\
AD3116b & $1.030^{+0.039}_{-0.039}$$^\dagger$ & $0.965^{+0.006}_{-0.006}$ & $0.986^{+0.001}_{-0.015}$ & $1060 \pm 38$ & $8.45 \pm 0.06$ \\
CoRoT-33b & $1.100^{+0.530}_{-0.530}$ & $0.808^{+0.005}_{-0.032}$ & $0.832^{+0.056}_{-0.012}$ & $1068 \pm 128$ & $8.47 \pm 0.22$ \\
RIK72b & $3.100^{+0.310}_{-0.310}$ & -- & $3.327^{+0.290}_{-0.242}$ & $497 \pm 33$ & $7.13 \pm 0.12$ \\
TOI-811b & $1.262^{+0.062}_{-0.062}$ & -- & $1.443^{+0.162}_{-0.208}$ & $764 \pm 22$ & $7.81 \pm 0.05$ \\
TOI-7019b & $0.821^{+0.015}_{-0.015}$ & $0.764^{+0.003}_{-0.002}$ & $0.767^{+0.001}_{-0.001}$ & $512 \pm 10$ & $7.12 \pm 0.04$ \\
TOI-263b & $0.910^{+0.070}_{-0.070}$ & $0.775^{+0.050}_{-0.008}$ & $0.779^{+0.013}_{-0.094}$ & $1559 \pm 77$ & $9.13 \pm 0.09$ \\
WASP-30b & $0.983^{+0.036}_{-0.036}$$^\dagger$ & $0.827^{+0.026}_{-0.018}$ & $0.849^{+0.037}_{-0.033}$ & $1266 \pm 28$ & $8.77 \pm 0.04$ \\
LHS6343c & $0.833^{+0.021}_{-0.021}$ & $0.850^{+0.062}_{-0.089}$ & $0.897^{+0.122}_{-0.044}$ & $485 \pm 7$ & $7.10 \pm 0.03$ \\
TOI-569b & $0.730^{+0.018}_{-0.018}$$^\dagger$ & $0.823^{+0.017}_{-0.013}$ & $0.846^{+0.023}_{-0.020}$ & $862 \pm 17$ & $8.10 \pm 0.03$ \\
CoRoT-15b & $0.943^{+0.120}_{-0.073}$ & $0.908^{+0.086}_{-0.036}$ & $0.889^{+0.033}_{-0.076}$ & $1390 \pm 80$ & $8.93 \pm 0.10$ \\
TOI-2119b & $1.083^{+0.031}_{-0.027}$ & $0.895^{+0.009}_{-0.054}$ & $0.926^{+0.037}_{-0.001}$ & $740 \pm 14$ & $7.78 \pm 0.03$ \\
KOI-415b & $0.823^{+0.022}_{-0.022}$$^\dagger$ & $0.772^{+0.015}_{-0.009}$ & $0.806^{+0.023}_{-0.024}$ & $329 \pm 7$ & $6.18 \pm 0.04$ \\
TOI-1982b & $1.080^{+0.040}_{-0.040}$ & $0.817^{+0.034}_{-0.020}$ & $0.871^{+0.023}_{-0.019}$ & $823 \pm 22$ & $7.99 \pm 0.05$ \\
KOI-3886b & $1.524^{+0.070}_{-0.072}$ & $0.908^{+0.012}_{-0.014}$ & $0.897^{+0.014}_{-0.001}$ & $1234 \pm 37$ & $8.72 \pm 0.05$ \\
TOI-4737b & $0.701^{+0.079}_{-0.059}$ & $0.851^{+0.041}_{-0.025}$ & $0.878^{+0.020}_{-0.029}$ & $802 \pm 47$ & $7.97 \pm 0.10$ \\
TOI-629b & $1.110^{+0.050}_{-0.050}$ & $1.149^{+0.126}_{-0.073}$ & $1.118^{+0.063}_{-0.115}$ & $1404 \pm 46$ & $8.91 \pm 0.06$ \\
TOI-2543b & $0.950^{+0.090}_{-0.090}$ & $0.823^{+0.007}_{-0.007}$ & $0.861^{+0.006}_{-0.005}$ & $988 \pm 50$ & $8.33 \pm 0.09$ \\
TIC63921468b & $0.830^{+0.027}_{-0.024}$ & $0.856^{+0.007}_{-0.007}$ & $0.891^{+0.001}_{-0.008}$ & $368 \pm 7$ & $6.61 \pm 0.03$ \\
TOI-5389Ab & $0.776^{+0.033}_{-0.035}$ & $0.769^{+0.021}_{-0.007}$ & $0.837^{+0.019}_{-0.021}$ & $557 \pm 15$ & $7.34 \pm 0.05$ \\
HIP33609b & $1.580^{+0.074}_{-0.070}$ & -- & $1.334^{+0.044}_{-0.052}$ & $1139 \pm 86$ & $8.43 \pm 0.13$ \\
LP261-75b & $0.898^{+0.015}_{-0.015}$ & $0.769^{+0.059}_{-0.007}$ & $0.839^{+0.018}_{-0.042}$ & $970 \pm 18$ & $8.30 \pm 0.03$ \\
NGTS-28Ab & $0.950^{+0.050}_{-0.050}$ & $0.790^{+0.232}_{-0.022}$ & $0.864^{+0.010}_{-0.169}$ & $1220 \pm 36$ & $8.70 \pm 0.05$ \\
NGTS-19b & $1.021^{+0.032}_{-0.032}$$^\dagger$ & $0.777^{+0.067}_{-0.011}$ & $0.866^{+0.002}_{-0.024}$ & $643 \pm 11$ & $7.52 \pm 0.03$ \\
TOI-2336b & $1.050^{+0.040}_{-0.040}$ & $0.875^{+0.015}_{-0.011}$ & $0.891^{+0.006}_{-0.012}$ & $1097 \pm 27$ & $8.52 \pm 0.04$ \\
EPIC201702477b & $0.871^{+0.033}_{-0.033}$$^\dagger$ & $0.785^{+0.029}_{-0.009}$ & $0.873^{+0.001}_{-0.005}$ & $516 \pm 12$ & $7.18 \pm 0.04$ \\
CoRoT-34b & $1.090^{+0.170}_{-0.160}$ & $1.035^{+0.022}_{-0.018}$ & $0.947^{+0.015}_{-0.011}$ & $2005 \pm 159$ & $9.56 \pm 0.14$ \\
TOI-7154b & $0.827^{+0.040}_{-0.037}$ & $0.800^{+0.033}_{-0.017}$ & $0.879^{+0.001}_{-0.009}$ & $840 \pm 25$ & $8.03 \pm 0.05$ \\
TOI-2533b & $0.850^{+0.040}_{-0.030}$ & $0.860^{+0.024}_{-0.012}$ & $0.886^{+0.004}_{-0.012}$ & $1028 \pm 26$ & $8.38 \pm 0.05$ \\
TOI-6508b & $1.030^{+0.030}_{-0.030}$ & $0.804^{+0.088}_{-0.002}$ & $0.884^{+0.001}_{-0.041}$ & $499 \pm 14$ & $7.11 \pm 0.05$ \\
TOI-2490b & $0.999^{+0.017}_{-0.017}$ & $0.815^{+0.008}_{-0.005}$ & $0.893^{+0.001}_{-0.001}$ & $482 \pm 8$ & $6.77 \pm 0.03$ \\
NGTS-7Ab & $1.380^{+0.140}_{-0.130}$ & -- & $1.907^{+0.465}_{-0.571}$ & $1881 \pm 108$ & $9.45 \pm 0.10$ \\
TIC13344668b & $0.896^{+0.054}_{-0.059}$ & $0.874^{+0.169}_{-0.031}$ & $0.913^{+0.003}_{-0.142}$ & $290 \pm 10$ & $5.94 \pm 0.06$ \\
TOI-5375b & $0.990^{+0.160}_{-0.160}$ & $0.902^{+0.148}_{-0.021}$ & $0.930^{+0.010}_{-0.131}$ & $1172 \pm 94$ & $8.63 \pm 0.14$ \\
TOI-148b & $0.831^{+0.018}_{-0.018}$$^\dagger$ & $0.915^{+0.002}_{-0.001}$ & $0.920^{+0.001}_{-0.001}$ & $1086 \pm 28$ & $8.50 \pm 0.04$ \\
TOI-2521b & $1.010^{+0.040}_{-0.040}$ & $0.915^{+0.001}_{-0.001}$ & $0.921^{+0.001}_{-0.001}$ & $1065 \pm 27$ & $8.46 \pm 0.04$ \\
Kepler-503b & $1.025^{+0.032}_{-0.032}$$^\dagger$ & $0.929^{+0.001}_{-0.001}$ & $0.932^{+0.001}_{-0.001}$ & $987 \pm 25$ & $8.33 \pm 0.04$ \\
Kepler-807b & $1.052^{+0.051}_{-0.049}$ & $0.932^{+0.002}_{-0.001}$ & $0.943^{+0.001}_{-0.001}$ & $422 \pm 12$ & $6.62 \pm 0.05$ \\
TOI-587b & $1.377^{+0.043}_{-0.040}$ & -- & $1.309^{+0.134}_{-0.288}$ & $1707 \pm 44$ & $9.28 \pm 0.04$ \\
ZTFJ2020+5033 & $1.050^{+0.010}_{-0.010}$ & $0.954^{+0.002}_{-0.001}$ & $0.945^{+0.001}_{-0.001}$ & $3037 \pm 110$ & $10.29 \pm 0.06$ \\
KOI-189b & $1.047^{+0.012}_{-0.012}$$^\dagger$ & $0.932^{+0.005}_{-0.001}$ & $0.948^{+0.001}_{-0.004}$ & $575 \pm 9$ & $7.36 \pm 0.03$ \\
TOI-1712b & $1.740^{+0.080}_{-0.070}$ & $1.055^{+0.001}_{-0.002}$ & $0.973^{+0.001}_{-0.001}$ & $1867 \pm 42$ & $9.43 \pm 0.04$ \\
TOI-746b & $0.950^{+0.090}_{-0.090}$ & $0.947^{+0.003}_{-0.001}$ & $0.966^{+0.001}_{-0.002}$ & $856 \pm 45$ & $8.07 \pm 0.09$ \\
\enddata
\tablecomments{A machine-readable version of this table will be made available.\\$^\dagger$Denotes re-estimated radii from \cite{Beatty2026}}
\end{deluxetable}

\end{document}